\documentclass[aps,prl,reprint,amsmath,amssymb,longbibliography]{revtex4-2}
\usepackage[T1]{fontenc}
\usepackage[utf8]{inputenc}
\usepackage{lmodern}
\usepackage{mathrsfs}
\usepackage{graphicx}
\usepackage{booktabs}
\usepackage{longtable}
\usepackage{needspace}
\usepackage{array}
\usepackage{xurl}
\usepackage[colorlinks=true,linkcolor=blue,citecolor=blue,urlcolor=blue]{hyperref}
\usepackage{xcolor}
\definecolor{knownblue}{RGB}{0,85,165}

\allowdisplaybreaks[2]
\hypersetup{pdfauthor={Song He and Xuhang Jiang}}

\newcommand{\integralrepo}{\href{https://github.com/windfolgen/svbwalkthrough}{\begin{NoHyper}\cite{ref18}\end{NoHyper}}}
\begin{document}

\title{The Four-Loop Stress-Tensor Correlator: Simplicity, OPE Data and Energy Correlators}
\hypersetup{pdftitle={The Four-Loop Stress-Tensor Correlator: Simplicity, OPE Data and Energy Correlators}}
\author{Song He}
\email{songhe@mail.itp.ac.cn}
\author{Xuhang Jiang}
\email{phamapku14@gmail.com}
\affiliation{New Cornerstone Laboratory, Institute of Theoretical Physics,
Chinese Academy of Sciences,
Beijing 100190, China}
\begin{abstract}
We present the four-loop four-point correlator of stress-tensor multiplets in planar \(\mathcal N=4\) supersymmetric Yang--Mills theory for arbitrary conformal cross ratios. Using bootstrap methods, we determine all 32 constituent conformal integrals, including two elliptic integrals. Remarkably, their sum reduces to just three single-valued multiple polylogarithmic functions and one elliptic function, together with their crossing images. On the Euclidean diagonal, the correlator simplifies further to generalized harmonic polylogarithms. The short-distance limit reproduces the four-loop Konishi anomalous dimension, while the light-cone limit yields an explicit four-loop formula for the squared OPE coefficients of twist-two operators at arbitrary positive even spin, providing new data for integrability. We further derive a twofold integral representation of the energy-energy correlator at N\(^3\)LO for separated detector angles, evaluate it numerically, and determine the back-to-back contact term and both leading-power and next-to-leading-power logarithms analytically.
\end{abstract}
\maketitle

\begingroup
\setlength{\parskip}{0pt}
The four-point function of stress-tensor multiplets in planar
\(\mathcal N=4\) supersymmetric Yang--Mills theory encodes a wealth of
physical observables. Its short-distance expansion gives access to the
scaling dimensions and three-point couplings of operators exchanged
in the operator product expansion (OPE)~\cite{ref2}, while its
continuation to Lorentzian kinematics determines the angular
distribution of energy measured by two detectors at
infinity~\cite{ref28,ref29}. Superconformal symmetry relates all
R-symmetry components of the interacting correlator, so that both
observables can be extracted from a single function of two conformal
cross ratios~\cite{ref1,ref19}.

Our knowledge of the perturbative integrand extends far beyond that
of the correlator itself. A hidden permutation symmetry among the
four external points and the Lagrangian insertions organizes the
integrand into a sum of so-called \(f\)-graphs~\cite{ref19,ref1}.
Graphical bootstrap rules have determined the planar integrand
through ten loops~\cite{ref25} and, more recently, through twelve
loops~\cite{ref26,ref27}, and are conjectured to fix it to all loop
orders. A further hidden ten-dimensional symmetry relates the
integrands for arbitrary external half-BPS charges, corresponding to
Kaluza--Klein modes~\cite{ref32}. The challenge is to perform the
integrations over the insertion points while retaining the full
dependence on the external cross ratios.

At three loops, the complete correlator was obtained by evaluating
the two nonladder integrals using leading singularities and
asymptotic expansions~\cite{ref20}. The same approach was also
applied to a four-loop example, and another four-loop integral was
subsequently evaluated using differential equations in dimensional
regularization~\cite{ref21}. A major obstacle at higher loops is
identifying the appropriate space of functions. Within the class of
single-valued multiple polylogarithms (svMPLs), considerable progress
has been made using graphical functions and single-valued
integration~\cite{ref22,ref6}, including an all-loop solution for
generalized ladders~\cite{refDrummond}. Magic identities and
bootstrap constraints have also been used to determine four-loop
integrals entering the Coulomb-branch amplitude~\cite{ref23},
followed by a systematic position-space bootstrap for a broader
class of four-point integrals~\cite{refJiang}. At four loops,
however, several lines of evidence point to functions beyond svMPLs. Elliptic
contributions were anticipated for certain graphs~\cite{ref31}
and have been encountered explicitly in a four-loop fishnet
integral~\cite{refFishnet}. An elliptic cut was also identified in
the chamber analysis of the four-loop correlator~\cite{ref4}.
We extend the bootstrap to the elliptic sector and obtain
analytic results for all conformal integrals entering the four-loop
correlator.

The OPE of the correlator has yielded three-loop structure constants
at arbitrary spin~\cite{ref8} and four-loop results for several low
spins~\cite{ref5,ref13}. For arbitrary external half-BPS charges,
short-distance expansions of conformal integrals have provided
further low-spin OPE data as well as a five-loop triple-wrapping
correction~\cite{refCGGP}. The latter was recently reproduced in a
ratio of Konishi couplings using a finite-coupling hexagon
formula~\cite{refBGS}. In Lorentzian kinematics, the relation between
correlators and event shapes~\cite{ref28,ref29} has led to the
energy-energy correlation (EEC) at next-to-leading order~\cite{ref30}
and an analytic twofold integral representation at
next-to-next-to-leading order~\cite{ref14}. The four-loop correlator
opens the way to determining both the four-loop OPE coefficients at
arbitrary spin and the EEC at N\(^3\)LO.

In this Letter, we obtain the complete planar four-loop correlator
from the 32 conformal integrals tabulated in Ref.~\integralrepo,
where their bootstrap data are also provided. Remarkably, despite
the presence of two elliptic integrals and additional algebraic
letters in the individual contributions, the full correlator
reduces to just three svMPLs and one elliptic integral, together
with their crossing images. Our result determines the functions
multiplying the rational prefactors appearing in the four-loop
chamber forms~\cite{ref4} and simplifies further to generalized
harmonic polylogarithms on the Euclidean diagonal. From its
light-cone limit, we derive an explicit four-loop formula for the
squared OPE coefficients of twist-two operators at arbitrary
positive even spin. We also obtain a twofold integral representation
of the EEC at N\(^3\)LO for separated detector angles and determine
analytically the finite back-to-back contact term left undetermined
in Ref.~\cite{ref16}, as well as both the leading-power and next-to-leading-power logarithms in the back-to-back limit.
\par\endgroup

\paragraph*{The complete four-loop correlator.}
The loop expansion of the four-point function is
\begin{equation}
\begin{aligned}
G=G_{\rm free}+\frac{\mathcal R}{x_{13}^2x_{24}^2}\sum_{\ell\ge1}a^\ell H_\ell(u,v),
\end{aligned}
\label{eq:1}
\end{equation}
where
\begin{equation}\label{eq:uv}
    u=z\bar z=\frac{x_{12}^2x_{34}^2}{x_{13}^2x_{24}^2}, \quad v=(1-z)(1-\bar z)=\frac{x_{14}^2x_{23}^2}{x_{13}^2x_{24}^2}.
\end{equation}
\noindent $G=\langle\mathcal O(x_1,y_1)\cdots\mathcal O(x_4,y_4)\rangle$, where \(\mathcal O(x,y)=y^Iy^J\operatorname{tr}(\phi_I\phi_J)\) is the dimension-two half-BPS scalar. Here \(G_{\rm free}\) is the free correlator and \(x_{ij}=x_i-x_j\). We use \(a=\lambda/(16\pi^2)\), with \(\lambda\) the planar 't Hooft coupling. The null vector \(y\) selects a polarization of the six adjoint scalars \(\phi_I\), and \(\mathcal R\) carries the polarization dependence~\cite{ref1,ref2}. Our result is the scalar coefficient \(H_4\) at order \(a^4\).

\begin{figure}[tb]
\centering
\includegraphics[width=\columnwidth]{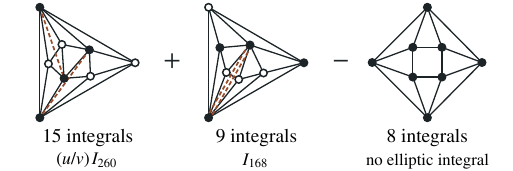}
\caption{Planar four-loop \(f\)-graphs, following Fig.~8 of Ref.~\cite{ref1}. The three graphs generate 15, 9, and 8 conformal integrals, respectively. Solid lines denote propagators and dashed lines denote numerator factors; for the first two graphs, open vertices mark the external choices for the elliptic entries (labeled as in Table~4 of Ref.~\cite{ref18}).}
\label{fig:fgraphs}
\end{figure}

Choosing four external vertices in each \(f\)-graph of Fig.~\ref{fig:fgraphs} and integrating over the other four gives \(15+9+8=32\) inequivalent integral contributions. Each entry carries the sign of its parent graph and its own symmetry factor. Summing over these entries and their six weighted crossings gives \(H_4\). In the example displayed in Fig.~\ref{fig:fgraphs}, the marked terms give \(\tfrac{u}{2v}I_{260}+I_{168}\), which are also drawn in Sec.~S1.

On the Euclidean sheet we choose \(\bar z=z^*\) with \(\operatorname{Im}z>0\). Crossing permutes \(0,1,\infty\). We write \(w(z)=1-z\), \(c(z)=1/z\), \(s(z)=z/(z-1)\) and \(F^g(z,\bar z)=F(g(z),g(\bar z))\) for \(g=w,c,s\). With \(d=z-\bar z\), the correlator reads
\onecolumngrid
\vspace*{1.3\baselineskip}
\begin{equation}
\boxed{\begin{aligned}
H_4={}&\frac{\mathcal A+u\mathcal A^c+v\mathcal A^s}{d^2}
+\frac1d\left[\mathcal B+\frac{u+1}{u-1}\mathcal L
-\frac{v+1}{v-1}\mathcal L^w
-\frac{u+v}{u-v}\mathcal L^s\right]+\frac{8}{d}(Q-Q^w-Q^s).
\end{aligned}}
\label{eq:2}
\end{equation}
\twocolumngrid

\noindent The three weight-eight single-valued multiple polylogarithms (svMPLs) obey
\[
 \mathcal A^w=\mathcal A,\quad \mathcal L^c=\mathcal L,\quad
 \mathcal B^c=\mathcal B^s=\mathcal B^w=-\mathcal B .
\]
Equations~\eqref{eq:sm-seeds} and~\eqref{eq:sm-seed-coefficients} give the seeds explicitly. The elliptic seed \(Q=d\,v I_{26}\) obeys \(Q^c=-Q\). Since \(d^c=-d/u\), the weighted crossing orbit of \(Q/d\) has three distinct images.

For the integral bootstrap, leading singularities fix the kinematic prefactors, and boundary expansions determine the functions and their integration constants~\cite{ref20,ref23,refJiang}. For \(I_{260}\) this step assumes the completeness of the ansatz in Sec.~S1. The elliptic parts of \(I_{260}\) and \(I_{168}\) both reduce to \(I_{26}\) (Fig.~\ref{fig:elliptic-graphs}).

Using the ten-dimensional uplift~\cite{ref32}, we also obtain the planar four-loop four-point functions of single-trace half-BPS operators for arbitrary external charges \(k_i\geq2\). The charge-dependent weights of the 32 integrals~\cite{refCGGP} retain combinations of external labelings that cancel when all four charges equal two.

The seed \(Q\) is a single integral of a weight-seven svMPL \(\mathcal K_7\) along a quartic curve,
\begin{gather}
Q(u,v)
=\int_{e(\rho)}^v\frac{d\xi}{y(\xi,\rho)}
\,\mathcal K_7(q_+(\xi),q_-(\xi)),\notag\\
y^2=(1+\xi-\rho\xi^2)^2-4\xi,\qquad \rho=\frac{u}{v^2},
\label{eq:3}
\end{gather}
\noindent where \(q_\pm=(1-\xi+\rho\xi^2\pm y)/2\) are the two arguments of the kernel. The lower endpoint \(e(\rho)\) is the root where \(Q\) vanishes, given in Eq.~\eqref{eq:sm-endpoint}. For \(u\leq1\), \(y(v,\rho)=d\) fixes the sheet. Inversion gives the value for \(u>1\).

\begin{figure*}[t]
\centering\includegraphics[width=.84\textwidth]{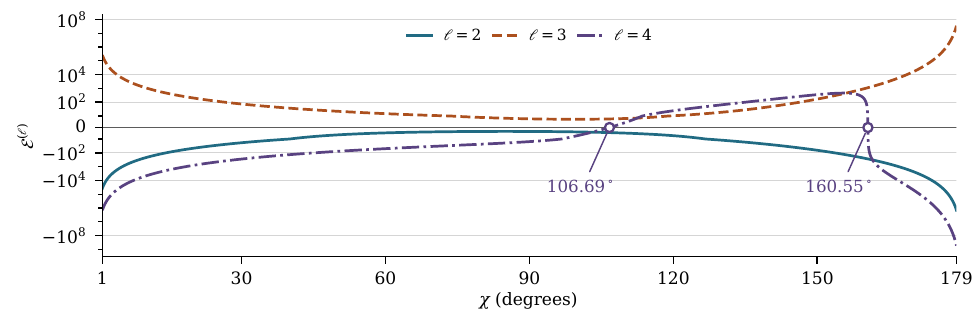}
\caption{Two-, three-, and four-loop EEC coefficients per unit \(\cos\chi\) for detector separations from \(1^\circ\) to \(179^\circ\). The circles mark where the four-loop coefficient changes sign. The vertical scale is symmetric logarithmic, with a linear region for \(|\mathcal E^{(\ell)}|\leq10\). The four-loop band combines twice the sampling standard error with the observed quadrature and interpolation variation.}
\label{fig:eec}
\end{figure*}

\paragraph*{Simplifications from crossing and the chambers.}
Crossing explains why individual graphs require more functions than their sum. Let \(U_g\) permute the cross ratios and include the conformal weight, so that \(U_w f=f^w\), \(U_c f=f^c/u\) and \(U_s f=f^s/v\). Averaging over the six permutations gives the projection \(\Pi=\tfrac16\sum_g U_g\). For any function \(f\),
\begin{equation}
\Pi(1-U_g)f=0.
\label{eq:4}
\end{equation}
\noindent We illustrate the cancellation using an integral in the individual graph basis involving algebraic letters, \(P_{\rm alg}\). With \(r^2=(1-u)^2-4v\), its two contributions combine into
\begin{equation}
\frac{uP_{\rm alg}}{d\,r}
+\frac{P_{\rm alg}^c}{u\,d\,r^c}
=(1-U_c)\frac{uP_{\rm alg}}{d\,r},
\label{eq:5}
\end{equation}
\noindent which has zero projection by Eq.~\eqref{eq:4}. The same argument removes the prefactors with denominators \(u+v-1\) and \(u-v-1\), including their integration constants. The two elliptic graphs combine differently. Before summing the six channels, their elliptic contribution is \((2Q-Q^w-Q^s)/d\). Writing \(E=Q/d\), this is \(2E+U_wE+U_sE\), so the channel sum gives \(4\sum_g U_g E\). Since \(U_c E=E\), each of the three distinct images occurs twice, giving the factor eight in Eq.~\eqref{eq:2}.

The polylogarithmic part of the complete correlator has seven rational prefactors,
\begin{equation}
\frac{(1,u,v)}{d^2},\qquad
\frac1d\left(\frac{u+1}{u-1},-\frac{v+1}{v-1},-\frac{u+v}{u-v}\right),
\qquad \frac1d.
\label{eq:6}
\end{equation}
\noindent The alternating svMPL and the elliptic combination share the last prefactor, \(1/d\), with coefficient \(\mathcal B+8(Q-Q^w-Q^s)\). The chamber construction of Ref.~\cite{ref4} organizes the four-loop integrand by the six orderings of the three distance products \(x_{12}^2x_{34}^2\), \(x_{14}^2x_{23}^2\) and \(x_{13}^2x_{24}^2\), and the two branches of their Gram square root. Pairing opposite orderings gives the two triples and the alternating prefactor in Eq.~\eqref{eq:6} (Sec.~S1). Integration supplies their coefficient functions. The Euclidean integration cycle fixes the elliptic boundary value in Eq.~\eqref{eq:3}.

\paragraph*{The correlator on the Euclidean diagonal.}
Placing the four separated insertions on a line sets \(z=\bar z=x\), with \(0<x<1\) for the ordering considered here. This one-parameter family still receives contributions from operators of every twist allowed in the OPE~\cite{ref11,ref12}. It provides a slice of the full correlator on which the elliptic functions simplify. The upper endpoint in Eq.~\eqref{eq:3} reaches the root where \(Q=0\). At this endpoint the quartic in Eq.~\eqref{eq:3} gives \(d^2=f(v,\rho)\). At fixed \(\rho\), changing variables from \(v\) to \(d\) gives \(\partial_d Q=2\mathcal K_7/\partial_v f\). At a simple root this derivative is finite, so the limit of \(I_{26}=Q/(vd)\) depends only on the boundary kernel,
\begin{equation}
 I_{26}\big(x^2,(1-x)^2\big)=-\frac{\mathcal K_7(x,x)}{2x(1-x^2)} .
 \label{eq:diagonal-I26}
\end{equation}
\noindent The same boundary kernel gives all three crossing images. Near a simple root each coefficient in the expansion transverse to the line involves only finitely many derivatives of this kernel. The elliptic dependence of the two-variable correlator is recovered when this series is summed.

The full diagonal correlator \(H_4(x^2,(1-x)^2)\) reduces to generalized harmonic polylogarithms with rational prefactors and integration kernels \(dx/(x-b)\) with \(b\in\{0,1,-1,\tfrac12,2\}\). The last three values occur when a moving letter of a two-variable polylogarithm meets the endpoint \(z=\bar z=x\). For example, \(z=1-\bar z\) gives \(x=1/2\). Although individual terms have poles there, the four points remain separated and their sum is regular. Combining the terms in Eq.~\eqref{eq:2} before taking the diagonal limit makes this cancellation explicit. Crossing sends \(x\) to \(1-x\), so the two short-distance endpoints probe the same OPE. Section~S2 evaluates the elliptic contribution at the midpoint and gives the short-distance expansion.

\paragraph*{The Konishi limit.}
As \(x\to0\) on the diagonal, the leading unprotected exchange in the singlet channel is the Konishi scalar, of dimension \(2+\gamma_K(a)\). Dividing its leading contribution by the tree-level result gives the normalized squared Konishi coupling times \(u^{\gamma_K(a)/2}\). The coefficient of \(\log u\) in the logarithm of this ratio is therefore \(\gamma_K(a)/2\). From Eq.~\eqref{eq:2} we obtain
\begin{equation}
 \gamma_K^{(4)}=-2496+576\zeta_3-1440\zeta_5 ,
 \label{eq:konishi-gamma}
\end{equation}
\noindent where a superscript \((\ell)\) denotes the coefficient of \(a^\ell\) and \(\zeta_n\) is the Riemann zeta value. This agrees with direct perturbative calculations~\cite{refFiam,refVeli} and with the integrability result including wrapping~\cite{refKonishi}. The constant term of the ratio itself gives the squared coupling, in agreement with the four-loop OPE and hexagon calculations~\cite{ref13,ref5,ref7}. Section~S2 gives the short-distance polynomial.

\paragraph*{All-spin OPE data.}
In the \(\mathbf{20}'\) representation of the R-symmetry group, there is one unprotected operator of classical twist two at every positive even spin \(J\). Twist is the scaling dimension minus the spin. For the spin-\(J\) operator let \(\gamma_J\) be its anomalous dimension and \(C_J\) its coupling to two external scalars. Its full dimension and tree-normalized squared coupling are
\begin{equation}
 \Delta_J=J+2+\gamma_J(a),\qquad
 f_J(a)=\left(\frac{C_J(a)}{C_J(0)}\right)^2 .
 \label{eq:9}
\end{equation}
\noindent Taking \(u\to0\) at fixed \(1-v\) isolates the lowest twist while retaining the contributions of every spin. Projecting onto the conformal block of spin \(J\) gives \(f_J^{(4)}\) for arbitrary positive even \(J\), extending the earlier results at \(J=2,4,6,8\)~\cite{ref5}. The same projection reproduces the four-loop anomalous dimensions \(\gamma_J^{(4)}\), including wrapping corrections~\cite{ref9,ref10}. Analytically continuing from even spins to \(J=-1+\omega\) and taking \(\omega\to0\), we reproduce all poles in \(\omega\) predicted for the four-loop anomalous dimension in Ref.~\cite{Marboe:2016igj}. The poles of the squared OPE coefficient also agree with Ref.~\cite{ref2}~\footnote{There is a typo in eq. (89) where the coefficient of $\zeta_5$ should be 22842 instead of 21970; we thank Vasco Gonçalve for confirming this.}.

Set \(Y=1-v\) and \(L=\log u\), and let \(H_4^{(0)}(L,Y)\) denote the leading term as \(u\to0\), including all powers of \(L\). Write \(c_{n,k}\) for the coefficient of \(Y^n L^k\) in the \(\mathbf{20}'\) block sum \(2Y^2H_4^{(0)}/(1-Y)\). The full four-loop coupling at positive even spin is
\begin{equation}
\begin{aligned}
 f_J^{(4)}&=\frac12\binom{2J}{J}
 \sum_{n=0}^{J}\sum_{k=0}^{4}2^k k!\,c_{n,k}\,
 [\eta^k]P^{\mathrm{shadow}}_{J,n}(\eta),\\
 P^{\mathrm{shadow}}_{J,n}(\eta)&=\frac{(-J-\eta/2)_{J-n}^{\,2}}{(-2J-\eta)_{J-n}\, (J-n)!}.
\end{aligned}
\label{eq:finite-spin}
\end{equation}
Here \((b)_p\) is the Pochhammer symbol and \([\eta^k]\) extracts the Taylor coefficient at zero. Only powers through \(Y^J\) enter the spin-\(J\) projection onto collinear blocks, as derived in Sec.~S3.

The \(\zeta_7\) coefficient of \(H_4^{(0)}\) is independent of \(L\) and equals \(-2940\log(1-Y)/Y\). Its projection gives a single harmonic number \(H_J=\sum_{k=1}^J 1/k\), while the \(\zeta_3^2\) term gives its square,
\begin{equation}
 \left.f_J^{(4)}\right|_{\zeta_3^2,\,\zeta_7}
 =384H_J^2\zeta_3^2+11760H_J\zeta_7 .
 \label{eq:ope-periods}
\end{equation}
\noindent For \(J=2\) the block sum starts at \(Y^2\) and Eq.~\eqref{eq:finite-spin} gives \(f_2^{(4)}=3c_{2,0}\). The exchanged operator belongs to the Konishi multiplet. Supersymmetry then identifies its normalized coupling with the scalar coupling measured in the short-distance check~\cite{ref2}. We find
\begin{equation}
\begin{aligned}
 f_2^{(4)}=3\big(&9952+1312\zeta_3+3920\zeta_5+288\zeta_3^2+5880\zeta_7\big).
\end{aligned}
\label{eq:konishi-coupling}
\end{equation}
\noindent This agrees with the four-loop hexagon calculation~\cite{ref7}.

\paragraph*{Energy-Energy Correlator.}
The EEC measures angular correlations in the energy flow produced
by the half-BPS source \(\mathcal O\)~\cite{refBasham,ref28,ref29}.
For two detectors separated by an angle \(\chi\), we set
\(\zeta=(1-\cos\chi)/2\). We denote the coefficient of
\(\widehat a^4\) by \(\mathcal E^{(4)}(\zeta)\), where
\(\widehat a=\lambda/(4\pi^2)=4a\). We use the density per unit
\(\cos\chi\), so that \(\int_0^1\mathcal E(\zeta)\,d\zeta=1/2\)
including endpoint terms.

For nearly opposite detectors, the double-light-cone limit of
the correlator determines the Sudakov logarithms~\cite{ref15,ref16}.
The constant term in the same limit fixes \(\mathscr H_4\), the
finite hard four-loop normalization of the back-to-back factorization
formula~\cite{ref15,ref17}. Matching to the endpoint distribution
then gives the coefficient \(c_1^{(4)}\) of
\(\delta(1-\zeta)\)~\cite{ref16}. We find
\begin{equation}
\begin{aligned}
\mathscr H_4
  &=\frac{12947}{192}\zeta_8+\frac{85}{16}\zeta_3\zeta_5
       +\frac{83}{48}\zeta_2\zeta_3^2,\\
c_1^{(4)}
  &=\frac{12947}{768}\zeta_8+\frac{309}{64}\zeta_3\zeta_5
       +\frac{73}{64}\zeta_2\zeta_3^2.
\end{aligned}
\label{eq:eec-endpoint}
\end{equation}
\noindent Our result for \(\mathscr H_4\) matches the prediction from the large-spin limit of hexagon form factors~\cite{refGeorgoudis}. Beyond the contact term, the logarithms divided by $1{-}\zeta$ also enter the endpoint as plus distributions. We derive all the leading-power and next-to-leading-power logarithms, which agree with the planar impact-parameter prediction~\cite{refImpactNLP} through the four highest logarithmic orders. Section~S4 details the matching and lists the resulting logarithms.

For \(0<\zeta<1\), let \(S_4(A,B)\) denote the double spectral
discontinuity of \(H_4/256\) at \(u=-A\), \(v=-B\), with
\(A,B>0\)~\cite{noteEECdisc}. Combining the dispersion relation
for energy correlators~\cite{ref28} with crossing, we obtain
\begin{equation}
\begin{aligned}
\mathcal E^{(4)}(\zeta)
={}&\frac{2}{\pi^2\zeta^2(1-\zeta)}\int_0^1\frac{dt}{t}
 \bigg[S_4(h,ht^2)\\
 &+S_4(h/t^2,h)-\int_0^\pi\frac{d\phi}{\pi}
 S_4(h/y,ht^2/y)\bigg],
\end{aligned}
\label{eq:angular-eec}
\end{equation}
\noindent where \(h=(1-\zeta)/\zeta\) and \(y=1+2t\cos\phi+t^2\),
with \(t\) the radial variable and \(\phi\) the azimuthal angle.
We integrate the two subtraction terms and the angular average
together on the sheets specified in
Eq.~\eqref{eq:sm-detector-contour}. Figure~\ref{fig:eec} compares
our numerical result with the two- and three-loop
coefficients~\cite{ref30,ref14}. The four-loop coefficient changes
sign near \(106.7^\circ\) and \(160.5^\circ\). We analyze the origin of this positive interval in Sec.~S5.

For nearly coincident detectors, the twist-two trajectory
contributes at detector spin three~\cite{refDMZ}. The light-ray
OPE probes the scalar trajectory in Eq.~\eqref{eq:9} at \(J=1\)
by analytic continuation from even spins~\cite{ref15,ref16}.
An explicit factor of the anomalous dimension in the detector
kernel selects the \((\log u)^k\) terms with \(1\leq k\leq4\).
Their projection reproduces all four collinear coefficients
of Ref.~\cite{ref16}, from \(\log^3\!\zeta/(24\zeta)\) down to
the constant multiplying \(1/\zeta\). 

\paragraph*{Discussion and outlook.}
Can the four-loop correlator be bootstrapped directly?
Caron-Huot et al.~\cite{refCHDispersive} combined dispersive
sum rules with the spectrum from integrability to reconstruct
the one-loop correlator. Together with integrated constraints
from localization, these methods yield finite-coupling bounds
on the Konishi coupling and on the correlator at fixed cross
ratios~\cite{refCHLocalization}. Can the weak-coupling expansions
of these constraints fix the elliptic contribution and the
period constants in an ansatz with the crossing structure of
Eq.~\eqref{eq:2}?

Beyond Konishi, the \(H_J^2\zeta_3^2\) and \(H_J\zeta_7\) terms
in Eq.~\eqref{eq:ope-periods} offer a test of finite-size
corrections to hexagon calculations at higher
spin~\cite{ref7,refEkhammar}. Exploring further applications of four-loop all-spin data is a natural next step.

The chamber forms account for the seven rational
prefactors~\cite{ref4}, but the geometric origin of the single
elliptic seed remains unclear. Tracking the contour in
Eq.~\eqref{eq:3} under crossing may help characterize the
single-valued elliptic functions entering the integral bootstrap.
It would also be interesting to study nonplanar \(f\)-graphs,
which contribute to giant-graviton correlators even at leading
order in the large-\(N\) expansion~\cite{ref33}. A preliminary leading singularity analysis finds that only two types of elliptic curves and their crossing images appear in all the integrals including those from nonplanar $f$-graphs, which indicates no more complex geometry for four-loop conformal integrals.

We have solved the elliptic seed in the four-loop contribution by bootstrap method. Its structure indicates that we may construct single-valued elliptic integrals in such way, extending the function space of single-valued multiple polylogarithms for four-point conformal case, maybe as a special case of those discussed in~\cite{Baune:2025ndr,Schlotterer:2025qjv}.

A closed form for the EEC at separated angles remains an open problem. An elliptic curve already appears at three loops~\cite{ref14}. What functions of the detector angle arise when the elliptic seed and its crossing images are integrated in Eq.~\eqref{eq:angular-eec}?

\begin{acknowledgments}
We thank Vasco Gonçalves, Deliang Zhong and Hua-Xing Zhu for useful discussions and comments on the draft, and Westlake University for its hospitality. We used ChatGPT (OpenAI) and Gemini (Google) to help analyze the OPE and the EEC and to prepare the manuscript. This work was supported by the New Cornerstone Science Foundation and by the National Natural Science Foundation of China under Grant Nos.~12225510 and 12247103.
\end{acknowledgments}

\clearpage
\onecolumngrid
\setcounter{page}{1}
\renewcommand{\thepage}{S\arabic{page}}
\setcounter{figure}{0}
\renewcommand{\thefigure}{S\arabic{figure}}
\renewcommand{\theHfigure}{supp.\arabic{figure}}
\setcounter{equation}{0}
\renewcommand{\theequation}{S\arabic{equation}}
\renewcommand{\theHequation}{supp.\arabic{equation}}
\begin{center}
{\large\bfseries Supplemental Material}\\[4pt]
The Four-Loop Stress-Tensor Correlator: Simplicity, OPE Data and Energy Correlators
\end{center}

We used ChatGPT to help develop the spin projection in Sec.~S3 and analyze the EEC limits in Secs.~S4 and S5. Checks on these calculations include the Konishi coupling in Eq.~\eqref{eq:konishi-coupling}, lower-spin anomalous dimensions $\gamma_{J}^{(4)}$ and the comparison of the back-to-back and collinear predictions in Sec.~S5. The ancillary Mathematica package \texttt{FourLoopResults.wl} (together with the accompanying plain-text data files \texttt{PureBasis4.txt}, \texttt{OrdinaryCutData.txt}, \texttt{EEC4AnglePanels.txt}, and \texttt{EEC4CurveTable.txt}, and the tutorial \texttt{UsageExample.wl}) provides the analytic correlator, all-spin twist-two OPE data, the resulting EEC, and pure-Mathematica numerical evaluators.

\section*{S1. Assembling the correlator}

\begin{figure}[htbp]
\centering
\includegraphics[width=.78\linewidth]{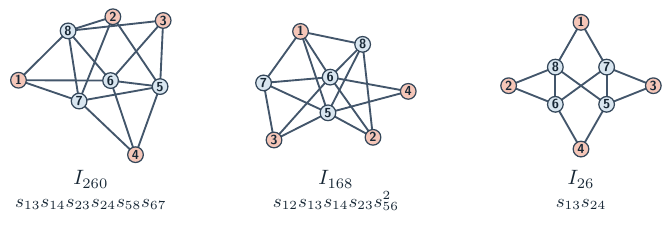}
\caption{The two elliptic basis integrals and their common scalar integral \(I_{26}\), in the labeling of Ref.~\integralrepo. Each edge gives \(1/s_{ij}\), with \(s_{ij}=x_{ij}^2\). Pink vertices are external. Each blue vertex is integrated with measure \(d^4x_j/\pi^2\). The numerator below each graph is multiplied by the common external factor \(s_{13}s_{24}\).}
\label{fig:elliptic-graphs}
\end{figure}

We adopt the integral ordering in Ref.~\integralrepo. The function \(P_i\)
is entry \(i\) of the pure function list in \texttt{fourloopPlanarPureBasis.m} on the GitHub repository.
From left to right, the graphs in Fig.~\ref{fig:fgraphs} give rows 1--15, 24--32 and 16--23 of Table~4 of Ref.~\integralrepo. Of the 32 entries, thirteen are supplied by bootstrap, thirteen by direct integration or earlier evaluations, and six by lower-loop products~\integralrepo. For entry \(r\), let \(T_r\) be the integral with its external distance factor, \(\sigma_r\) its sign and \(h_r\) the number of graph symmetries preserving the set of external vertices. Then
\[
 H_4=\mathscr S\sum_{r=1}^{32}\frac{4\sigma_r}{h_r}\,T_r,
 \qquad \mathscr S=\sum_{g\in S_3}U_g .
\]
$U_{g}$ denotes the permutation of external legs. Internal relabelings cancel the insertion factor \(1/4!\). The 24 external orderings give four copies of each crossing channel, which explains the coefficient $4$ in the above expression.
Our \(H_4\) equals the \(F^{(4)}\) of Costa et al.~\cite{ref2} and \(4^4 x_{13}^2x_{24}^2 F^{(4)}\) in the convention of Eden et al.~\cite{ref1}, who use the coupling \(4a\). The integrands for half-BPS operators of other charges are related by the ten-dimensional symmetry of Ref.~\cite{ref32}. They are given by different linear combinations of the same set of conformal integrals.
The three polylogarithmic seeds in Eq.~\eqref{eq:2} are
\begin{equation}
\begin{gathered}
\mathcal A=\sum_{g\in\{1,w\}}(a_0+a_u^c+a_v^s)^g,\\
\mathcal L=\sum_{g\in\{1,c\}}(\ell_u-\ell_v^w-\ell_{uv}^s)^g,\qquad
\mathcal B=\sum_{g\in S_3}\operatorname{sgn}(g)\,b_0^g,
\end{gathered}
\label{eq:sm-seeds}
\end{equation}
where
\begin{equation}
\begin{aligned}
a_0={}&-\tfrac{16}{3}P_3+4P_{12}+\tfrac12P_{24}-P_{27}+\tfrac12P_{43},\\
a_u={}&4P_3+4P_{22}+\tfrac12P_{23}-P_{24}
+\tfrac53P_{37}+\tfrac56P_{43},\\
a_v={}&-4P_3+2P_{17}+\tfrac{11}{3}P_{24}+\tfrac76P_{27}
-2P_{30}+P_{38}+\tfrac12P_{42},\\
\ell_u={}&P_6+2P_8-2P_9+P_{15}-2P_{20}
+\tfrac14P_{25}+\tfrac14P_{26}+\tfrac13P_{35},\,\ell_v=-4P_{10}+2P_{16}+\tfrac{14}{3}P_{19}-\tfrac12P_{41},\,\ell_{uv}=\tfrac13P_{36}+\tfrac12P_{40},\\
b_0={}&6P_1+2P_2+4P_4+2P_5-P_6+4P_7-2P_8+2P_9+4P_{10}+4P_{13}+2P_{14}-P_{15}+2P_{18}+\tfrac43P_{19}\\
&-2P_{20}
-\tfrac14P_{25}+\tfrac14P_{26}-2P_{28}-4P_{29}-2P_{31}-4P_{32}+4P_{33}
+\tfrac23P_{34}-\tfrac13P_{35}+\tfrac13P_{36}+P_{39}-\tfrac12P_{40}-\tfrac12P_{41}.
\end{aligned}
\label{eq:sm-seed-coefficients}
\end{equation}
Figure~\ref{fig:elliptic-graphs} shows the two elliptic entries and their common scalar integral. In the integral basis,
\(I_{168}=2v I_{26}+R_{168}\) and
\(u I_{260}=R_{260}+I_{168}^s+vI_{168}^w\), with
polylogarithmic remainders $R_{168}$ and $R_{260}$. The subscripts are the labels of integrals in the 412 basis~\integralrepo. The expression for \(R_{260}\) uses the four-cut ansatz of Ref.~\integralrepo. It assumes that the four cuts span the auxiliary integral and that the chosen words and periods span the remainder. These assumptions have been checked independently. Before the crossing sum $\mathscr S$, their elliptic terms give \((2Q-Q^s-Q^w)/d\), where \(Q=dv I_{26}\).
For \(E=Q/d\), inversion gives \(U_c E=E\).
Since \(d^s=-d/v\) and \(d^w=-d\), each of the two
minus signs becomes a plus in the projection. Writing \(\mathcal I_{\rm ell}=(Q-Q^w-Q^s)/d\), we find
\begin{equation}
 \mathscr S\!\left[(2Q-Q^s-Q^w)/d\right]
 =4\mathscr S E=8(E+U_sE+U_wE)=8\mathcal I_{\rm ell}.
 \label{eq:sm-orbit}
\end{equation}
In terms of the original integrals this gives \(\mathcal I_{\rm ell}=vI_{26}+uI_{26}^w+v^{-2}I_{26}^s\). Finally, we note that the relations between the pure basis like \(P_{21}=-P_{11}^c\) can remove additional denominator orbits. For example, the algebraic difference in Eq.~\eqref{eq:5} vanishes with its integration constants.

The rational prefactors follow independently from the chamber forms of
Ref.~\cite{ref4}. Write \((a,b,c)\) for an ordering of the distance products
\(S=x_{12}^2x_{34}^2\), \(T=x_{14}^2x_{23}^2\) and \(U=x_{13}^2x_{24}^2\), with \(S/U=u\), \(T/U=v\) and \(\Delta=Ud\). Summing the two
branches with \(\mathcal G=\tfrac12\sum_{abc,\epsilon}
\omega_{abc}^{\epsilon}\Omega_{abc}^{\epsilon}\) and stripping the
common determinant factor \(\mathscr K\) gives
\begin{equation}
\begin{aligned}
 \frac{\mathcal G}{\mathscr K}&=
 2\sum_{(a,b,c)}\!\left[
 \frac{A_c}{a(b-a)}+
 \frac{B+(b-a)C_{ba}+(c-a)C_{ca}+(c-b)C_{cb}}{a(b-a)(c-b)}
 \right]\\
 &=\frac{2}{STU}\left[\sum_i i A_i+B+\sum_{i\ne j}i C_{ij}\right], \quad i,j\in \{S,T,U\}.
\end{aligned}
 \label{eq:sm-forms}
\end{equation}
The second equality is a partial-fraction identity in the six orderings and
holds for arbitrary loop forms \(A_i,B,C_{ij}\). For each unordered pair put
\(P_{ij}^{\rm ch}=\Delta(i-j)C_{ij}\). Then
\begin{equation}
 iC_{ij}+jC_{ji}=
 \frac{1}{2\Delta}\left[P_{ij}^{\rm ch}+P_{ji}^{\rm ch}
 +\frac{i+j}{i-j}(P_{ij}^{\rm ch}-P_{ji}^{\rm ch})\right].
 \label{eq:sm-pair}
\end{equation}
The symmetric parts join \(\Delta B\) in the coefficient of \(1/\Delta\).
Writing \(iA_i=i(\Delta^2 A_i)/\Delta^2\) gives the remaining three terms.
In \(U[STU\,\mathcal G/(2\mathscr K)]\) these give the \(3+3+1\) prefactors
in Eq.~\eqref{eq:6}. The Feynman integration cycle fixes the periods
of the functions multiplying them.

\needspace{8\baselineskip}
\section*{S2. The Euclidean diagonal and the Konishi limit}

Parameterizing $(u,v)$ with $(\rho\xi^2,\xi)$ where $\rho=u/v^2$ is a constant, for \(\operatorname{Im}z>0\) and \(u\le1\), the contour in Eq.~\eqref{eq:3}
starts at the Gram root \(e(\rho)\) and ends at \(\xi=v\) on the sheet
\(y(v,\rho)=d\). The arguments of the kernel and the endpoint are
\begin{equation}
e(\rho)=\frac4{(1+\sqrt{1+4\sqrt\rho})^2},\qquad
q_\pm(\xi)=\frac{1-\xi+\rho\xi^2\pm y(\xi,\rho)}2.
\label{eq:sm-endpoint}
\end{equation}
The boundary condition is \(Q(\rho e^2,e)=0\).
For \(u>1\), inversion gives \(I_{26}(u,v)=u^{-2}I_{26}(1/u,v/u)\).
The Wolfram file \texttt{fourloopI26.m} in Ref.~\integralrepo\ gives the elliptic integral with its explicit weight-seven kernel.

On the one-dimensional characteristic curve $(\rho\xi^2,\xi)$, \(2u\partial_u+v\partial_v=\xi\partial_\xi\), and the Gram relation \(d^2=(1-u-v)^2-4uv\) gives the quartic of Eq.~\eqref{eq:3}. Its homogeneous period equation has regular solution \({}_2F_1(\tfrac12,\tfrac12;1;16\rho)\). The physical integral has the inhomogeneous kernel \(\mathcal K_7\) and a moving lower endpoint. Boundary expansions and graph symmetries fix the 401 kernel coefficients within the bootstrap ansatz. The solution obeys all 2746 linear equations and contains 36 binary weight-seven words, twelve words with moving letters and six weight-four words multiplied by \(\zeta_3\)~\integralrepo.

To see what happens on the diagonal, put \(f(v,\rho)=(1+v-\rho v^2)^2-4v\).
At a simple root, \(d^2=f\) and the differential equation at fixed \(\rho\)
gives
\begin{equation}
 \partial_d Q=\frac{2\mathcal K_7}{\partial_v f},\qquad
 F(s):=\left.I_{26}\right|_{u=s^2,\,v=(1-s)^2}
 =\left.\frac{1}{v}\partial_d Q\right|_{d=0}
 =-\frac{\mathcal K_7(s,s)}{2s(1-s^2)}  .
 \label{eq:sm-diagonal}
\end{equation}
Indeed \(Q=dvI_{26}\) vanishes at a regular diagonal point, and
\(\partial_v f=-4s(1+s)/(1-s)\) at fixed \(\rho\) there.
This gives the boundary identity in Eq.~\eqref{eq:sm-diagonal} for \(0<|s|<1\). The inversion map gives
\(F(s)=s^{-4}F(1/s)\). At the exceptional crossed point \(s=-1\) the
kernel vanishes and \(F(-1)=\partial_s[\mathcal K_7(s,s)]_{s=-1}/4\).
The three crossed integrals on the diagonal are therefore
\begin{equation}
\begin{gathered}
F(s)=-\frac{\mathcal K_7(s,s)}{2s(1-s^2)},\\
\begin{aligned}
\mathcal I_{\rm ell,diag}(x)={}&(1-x)^2F(x)+x^2F(1-x)+\frac{F(-x/(1-x))}{(1-x)^4}.
\end{aligned}
\end{gathered}
\label{eq:sm-diag-cross}
\end{equation}
For example, at the symmetric midpoint,
\(8\mathcal I_{\rm ell,diag}(1/2)=2264.870467434114\ldots\). The same fixed-$\rho$ expansion fixes all transverse derivatives away from the line $d=0$: expanding \(2\mathcal K_7/\partial_v f=\sum_{n\ge0}a_n d^{2n}\) at fixed \(\rho\) integrates termwise to \(vI_{26}=\sum_{n\ge0}a_n d^{2n}/(2n+1)\).

For the ordinary polylogarithmic part, define \(N:=d^2(H_4-8\mathcal I_{\rm ell})\). Because \(H_4-8\mathcal I_{\rm ell}\) is regular on the diagonal \(z=\bar z=x\), \(N\) vanishes as \(O(d^2)\) with \((\partial_z-\partial_{\bar z})^2(d^2)=8\), so taking two transverse derivatives at fixed \(x=(z+\bar z)/2\) isolates \(h_{4,\rm ord}(x)=\tfrac18(\partial_z-\partial_{\bar z})^2 N|_{z=\bar z=x}\) by L'H\^opital's rule. Every svMPL word in the basis contains at most one of the three moving letters \(\{1/\bar z,\, 1-\bar z,\, \bar z/(\bar z-1)\}\) alongside \(\{0,1,\bar z\}\). In the single-valued completion, logarithmic derivatives of letter differences close within each family and produce on \(z=\bar z=x\) only the additional factors \(x+1\), \(2x-1\), and \(x-2\), respectively; hence differentiating and taking the finite part yields one-variable MPLs on the five-letter alphabet \(\{0,1,-1,\tfrac12,2\}\). Although individual terms carry poles at \(x=1/2\) (where \(z=1-\bar z\)), the four points remain non-coincident there and all poles cancel once the rational prefactors in Eq.~\eqref{eq:2} are combined prior to setting \(z=\bar z=x\). The other two poles, $x=-1$ and $2$, which are related to $x=1/2$ by crossing, are spurious for the same reason.

To isolate the Konishi OPE limit \(x\to 0\) while exhibiting crossing \(x\mapsto x/(x-1)\) explicitly, we introduce the radial coordinate \(w:=x/(1+\sqrt{1-x})^2\) of Ref.~\cite{ref11} (so \(x=4w/(1+w)^2\) and crossing sends \(w\mapsto -w\)) and strip the conformal weight \((1+w)^4\) from \(h_4(x):=H_4(x^2,(1-x)^2)\):
\begin{equation}
\begin{gathered}
\widehat h_4(w):=\frac{h_4(4w/(1+w)^2)}{(1+w)^4}
=\widehat h_4(-w),\\
\widehat h_4(w)=P_4\!\left(\log(16w^2)\right)
+O\!\left(w^2(1+|\log w|^4)\right).
\end{gathered}
\label{eq:sm-radial}
\end{equation}
The Konishi multiplet (dimension \(\Delta_K=2+\gamma_K\)) is the unique non-identity singlet primary of classical dimension below four. Its diagonal scalar block starts as \(x^{\Delta_K}(1+\Delta_K x/2+O(x^2))\), whereas the singlet prefactor has no linear term in \(x\). Consequently the \(O(x^0)\) and \(O(x^1)\) terms of \(H_4\) are controlled entirely by \(P_4(L)\) and \(x[P_4(L)+P'_4(L)]\) with \(L=\log x^2\), while higher singlet primaries enter only at \(O(x^2)\). Expanding the signed graph sum by regions gives
\begin{equation}
\begin{aligned}
P_4(L)={}&9L^4-144L^3+(1008+216\zeta_3)L^2
 -(3520+624\zeta_3+1320\zeta_5)L+4976+656\zeta_3+144\zeta_3^2+1960\zeta_5+2940\zeta_7 .
\end{aligned}
\label{eq:sm-konishi}
\end{equation}
Let \(f_K(a)\) be the squared OPE coupling of two external scalars to Konishi normalized by its tree value; the leading scalar exchange satisfies \(1+6\sum_{\ell\ge1}a^\ell P_\ell(L)=f_K(a)\exp[\gamma_K(a)L/2]\). Taking the logarithm and extracting \([a^4 L]\) reproduces \(\gamma_K^{(4)} = -2496+576\zeta_3-1440\zeta_5\) in Eq.~\eqref{eq:konishi-gamma}, all higher powers \(L^4,L^3,L^2\) cancel identically against lower loops, and the constant term gives \([a^4]f_K=6P_4(0)\). The same polynomial \(P_4(L)\) is independently verified by the ordered boundary expansion of the integrated functions (first in \(\bar z\), then in \(z\) with \(\log(z\bar z)\) held symbolic), the fixed-direction graph expansion, and the wrapping calculation of Ref.~\cite{refKonishi}.

\needspace{8\baselineskip}
\section*{S3. From the light-cone function to OPE coefficients}

In the $\mathbf{20}^{\prime}$ OPE channel of two half-BPS scalars $\mathcal{O}(x_1)\mathcal{O}(x_2)$, there is exactly one unprotected twist-two primary $\mathcal{O}_{J}$ at every positive even spin $J$, that is, $J=2,4,6,\ldots$. Its full scaling dimension is $\Delta_{J}=J+2+\gamma_{J}(a)$, with $\gamma_{J}(a)$ its anomalous dimension. In this section, we show how to extract the complete four-loop twist-two OPE data Eqs.~\eqref{eq:9}--\eqref{eq:ope-periods} at every positive even spin \(J\). 

Consider the light-cone limit: taking \(u\to0\) at fixed \(0<Y=1-v<1\) on the branch \(\bar z\to0\), \(z\to Y\), keeping all powers of \(L=\log u\). An operator of dimension $\Delta$ and spin $J$ will contribute schematically as $u^{\tau/2}Y^{J}$, where $u$ measures the transverse distance and $Y$ measures the longitudinal separation along the light cone. Since $\tau:=\Delta-J$ is the twist and $\tau=2$ is the leading twist, extracting twist-two OPE data is equivalent to taking the leading contribution of $u$ in the light-cone limit. On the one hand, we can take the light-cone limit of the conformal block in the twist-two OPE channel (left hand side of Eq.~\eqref{eq:match}). On the other hand, we can project Eq.~\eqref{eq:1} onto the $\mathbf{20}^{\prime}$ channel and take its leading $u$ contribution (right hand side of Eq.~\eqref{eq:match}). This gives the following identity
\begin{equation}\label{eq:match}
\begin{aligned}
     \sum_{J\ge 0,\; J\text{ even}} \alpha_J(a)\,u^{\gamma_J(a)/2}\,B_J(\gamma_J(a);Y)&=\frac{2-Y}{1-Y}+\sum_{\ell\ge 1}a^{\ell}\frac{2Y^2}{1-Y}H^{(0)}_{\ell}(L,Y) ,\quad L=\log u\\
     B_{J}(\eta;Y)&=Y^{J}{}_2F_{1}(J+1+\frac{\eta}{2},J+1+\frac{\eta}{2};2J+2+\eta;Y).
\end{aligned}
\end{equation}
where \(\alpha_J(a)\) is the \textbf{squared block coefficient}, with tree-level value \(\alpha_J^{(0)} = 2/\binom{2J}{J}\) and \textbf{tree-normalized coupling} \(f_J(a) = \alpha_J(a)/\alpha_J^{(0)}\) as defined in Eq.~\eqref{eq:9}. \(H^{(0)}_{\ell}\) is the \(u^0\) piece of \(H_{\ell}\). $B_{J}(\eta;Y)$ is the four-dimensional collinear conformal block for twist $\eta+2$ and spin $J$.
We can also collect the left hand side in the coupling $a$, which results in the following definition and equations:
\begin{equation}\label{eq:defC}
\begin{aligned}
    \mathcal C(u,Y):=&\sum_{J\ge 2,\; J\text{ even}} \alpha_J(a)\,u^{\gamma_J(a)/2}\,B_J(\gamma_J(a);Y)=\mathcal C_{0}(Y)+\sum_{\ell\ge 1}a^{\ell}\mathcal C_{\ell}(L,Y) \\
    \mathcal{C}_{0}(Y)=&\frac{2-Y}{1-Y}+\frac{2\log(1-Y)}{Y},\quad \mathcal{C}_{\ell}(L,Y)=\frac{2Y^2}{1-Y}H_{\ell}^{(0)}(L,Y)
\end{aligned}
\end{equation}
where the protected $J=0$ part $-2\log(1-Y)/Y$ has been subtracted in the definition. In the light-cone limit, the moving letters \(\bar z,\bar z/(\bar z-1),1-\bar z,1/\bar z\) tend to \(0,0,1,\infty\), respectively, so shuffle regularization collapses all 43 svMPLs to ordinary harmonic polylogarithms (HPLs) in \(Y\) on \(\{0,1\}\)~\cite{ref6}:
\begin{equation}
\begin{gathered}
H_4^{(0)}(L,Y)=\sum_{k=0}^4L^k
\left[\frac{A_k(Y)}{Y^2}+\frac{B_k(Y)}Y\right],\quad \mathcal{C}_{4}=\frac{2Y^2}{1-Y}H^{(0)}_4=\sum_{n\ge 0}\sum_{k=0}^{4}c_{n,k}Y^{n}L^{k}.
\end{gathered}
\label{eq:sm-lightcone-full}
\end{equation}
where \(A_k,B_k\) collect HPLs multiplying the two rational prefactors at each logarithmic order. Especially, for the elliptic seed write \(G=vI_{26}\), at the boundary of light-cone limit, $d=Y,y(\xi,\rho)=t:=1-\xi$ and \((q_+,q_-)=(t,0)\). $\log q_{+}q_{-}\to L+2\log(\xi/v)$, therefore let \(\mathcal P_k(t)\) denote the coefficient of \([\log q_{+}q_{-}]^k\) at the boundary in the kernel of Eq.~\eqref{eq:3}, the leading term of elliptic seed can be extracted as
\begin{equation}
YG^{(0)}(L,Y)=-\int_0^Y\frac{dt}{t}\sum_{k=0}^4
\left[L+2\log\frac{1-t}{1-Y}\right]^k\mathcal P_k(t).
\label{eq:sm-lc-ell}
\end{equation}
The crossed channel adds \(G^{(0)}(L-\log v,-Y/v)/v\), with the contour and root continued together. The remaining channel, $uI_{26}(v,u)$, does not contribute at leading order due to the additional $u$. Expanding the full basis in this way gives 481 nonzero HPL coefficients in Eq.~\eqref{eq:sm-lightcone-full}, including the constant term in \(L\).

Now, to isolate the spin-\(J\) contribution on the left hand side of Eq.~\eqref{eq:defC}, we apply the shadow projection technique~\cite{refFGGP,refDO03,refSD12,refCH17}. First we fix a formal parameter \(\eta\) and pair \(\widehat k_{s+1+\eta/2}(Y) := Y^{1+\eta/2}B_s(\eta;Y)\) with the Weyl-reflected spin-\(J\) shadow \(\widehat k_{-J-\eta/2}(Y)\) using the contour integral \(\operatorname{Res}_{Y=0}\frac{dY}{Y^2}\)~\cite{refFGGP,refSD12,refCH17}. The \(SL(2,\mathbb R)\) collinear Casimir operator~\cite{refDO03} 
\begin{equation}
    \mathcal{D}_{Y}:=Y^2\frac{d}{dY}\left[(1-Y)\frac{d}{dY}\right],\quad \mathcal{D}_{Y}\widehat k_{h}(Y)=h(h-1)\widehat k_h(Y)
\end{equation}
is self-adjoint under this pairing and its eigenvalues on \(\widehat k_{s+1+\eta/2}\) and \(\widehat k_{-J-\eta/2}\) differ by \((s-J)(s+J+1+\eta)\). For $s\ne J$, we have
\begin{equation}
\begin{aligned}
    (s-J)(s+J+1+\eta)\oint_{|Y|=\epsilon}\frac{dY}{2\pi i}\frac{1}{Y^2}\widehat k_{-J-\eta/2}(Y)\widehat k_{s+1+\eta/2}(Y)=0
    \Rightarrow \oint_{|Y|=\epsilon}\frac{dY}{2\pi i}\frac{1}{Y^2}\widehat k_{-J-\eta/2}(Y)\widehat k_{s+1+\eta/2}(Y)=0.
\end{aligned}
\end{equation}
The projection is 0. For $s=J$, $\widehat k_{-J-\eta/2}(Y)\widehat k_{J+1+\eta/2}(Y)=Y+\mathcal{O}(Y^2)$, the residue integral gives unity. Therefore we have the following shadow projection formula
\begin{equation}
    \oint_{|Y|=\epsilon}\frac{dY}{2\pi i}\frac{1}{Y^2}\widehat k_{-J-\eta/2}(Y)\widehat k_{s+1+\eta/2}(Y)=\delta_{J,s}.
\end{equation}
Now we apply the above projection to $Y^{1+\eta/2}\mathcal{C}(u,Y)$. It gives us a raw projection kernel with given $\eta$ for spin $J$:
\begin{equation}
     P_{J,n}^{\mathrm{shadow}}(\eta)
    := \frac{(-J-\eta/2)_{J-n}^2}{(-2J-\eta)_{J-n}\,(J-n)!}=\alpha_{J}^{(0)}G_{J}(\eta)R_{J,n}(\eta)
    \qquad (0 \le n \le J),
\end{equation}
where we have factored out \(\alpha_J^{(0)}\) and the dimensionless \textbf{shadow normalization} \(G_J(\eta)\) (defined by \(G_J(0)=1\)), leaving the polynomial \textbf{reduced projection kernel} \(R_{J,n}(\eta)\),
\begin{equation}
G_J(\eta)=\frac{(1+\eta/2)_J^2(2J)!}{(1+\eta)_{2J}(J!)^2},\qquad
R_{J,n}(\eta)=\frac{(-1)^{J-n}(1+\eta)_{J+n}}
 {2(J-n)!(1+\eta/2)_n^2}\quad(0\le n\le J).
\label{eq:sm-ope-kernel}
\end{equation}
Since this projection depends on the common parameter $\eta=\gamma_{J}(a)$, which is not universal across different spins $J$ and whose expression is not known a priori, we promote $\eta$ to $2\partial_{L}$, which directly generates $\gamma_{J}(a)$ when acting on $u^{\gamma_J(a)/2}=e^{\gamma_J(a)L/2}$.
Dividing out \(G_J(\gamma_J)\) defines the \textbf{reduced squared coupling} \(\beta_J(a) := f_J(a)/G_J(\gamma_J(a))\).
Replacing \(\eta\) by the derivative and setting \(L=0\) yields the $m$-th moment \(M^{(\ell)}_m(J)=[a^\ell]\beta_J\gamma_J^m\),
\begin{equation}
\begin{aligned}
    M_m^{(\ell)}(J)
    = \left.(2\partial_L)^m \sum_{n=0}^{J} R_{J,n}(2\partial_L)\,[Y^n]\mathcal{C}_\ell(L,Y)\right|_{L=0}=  \sum_{n=0}^{J}\sum_{k=m}^{\ell} 2^k k!\,\bigl([\eta^{k-m}]R_{J,n}(\eta)\bigr)\,c_{n,k},
\end{aligned}
\label{eq:sm-proj}
\end{equation}
The truncations follow from \(B_J=O(Y^J)\) and the degree-$\ell$ polynomial in \(L\). Once the moments $M^{(\ell)}_m(J)$ ($0 \le m \le \ell$) are found, the physical coupling is restored by:
\begin{equation}
  f_J^{(\ell)} = \sum_{m=0}^{\ell} \big([\eta^m] G_J(\eta)\big)\,M_m^{(\ell)}(J),
  \qquad
  \alpha_J^{(\ell)} = \frac{2}{\binom{2J}{J}}\,f_J^{(\ell)},
  \label{eq:f-from-M}
\end{equation}
where the zeroth moment $M_0^{(\ell)}(J) = \beta_J^{(\ell)}$ and the superscript ${}^{(\ell)}$ denotes the contribution at order $a^{\ell}$. The higher moments encode all the products of lower-loop couplings and anomalous dimensions.

To turn Eq.~\eqref{eq:sm-proj} into closed formulas valid for all even \(J\) instead of evaluating them for each $J$ separately, we first sum $M^{(\ell)}_{m}(J)$ (thus \(R_{J,n}(\eta)\) at fixed \(n\)) against \(t^J\), then solve its analytic results and extract the coefficients of $t^J$ at last. With \(\delta=\eta/2\) and \(\xi=t/(1+t)^2\), the binomial series gives
\begin{equation}
\sum_{J=0}^{\infty}M_{m}^{(\ell)}(J)t^{J}=\sum_{k=m}^{\ell}2^{k}k!\sum_{n=0}^{\infty}c_{n,k}[\eta^{k-m}]\left(\sum_{J=n}^{\infty}R_{J,n}(\eta)t^{J}\right),\quad\sum_{J\ge n}R_{J,n}(2\delta)t^J=
\frac{1}{2(1+t)^{1+2\delta}}
\frac{(1+2\delta)_{2n}}{(1+\delta)_n^2}\,\xi^n.
\label{eq:sm-ope-gen}
\end{equation}
Denoting by \(b_w(n)\) the HPL coefficient \([Y^n]H_w(Y)\) weighted by \(\frac{(1+2\delta)_{2n}}{(1+\delta)_n^2}\), the two HPL differential kernels \(dY/Y\) and \(dY/(1-Y)\) yield \(n b_{0w}(n)=b_w(n)\) for analytic words together with the recursion
\begin{equation}
n(n+\delta)b_{1w}(n)=4(n-\tfrac12+\delta)
\big[(n-1)b_{1w}(n-1)+b_w(n-1)\big].
\label{eq:sm-ope-rec}
\end{equation}
Since \(n+\delta\) is invertible order by order in \(\delta\) for \(n\ge 1\), iterating from \(H_\varnothing=1\) and \(H_w(0)=0\) (\(w\neq\varnothing\)) determines every \(\sum_{n\ge 1} b_w(n)\xi^n\) uniquely. Using \(1-4\xi=(1-t)^2/(1+t)^2\) to change variables from \(\xi\) back to \(t\) produces HPLs in \(t\) on \(\{0,\pm 1\}\) through order \(\delta^4\). For each zeta period, the even-spin series reduces to the even part of \(P(t)/(1-t)\) with strict nested sums as coefficients, which inclusion--exclusion on equal adjacent indices converts to the weak-nesting sums in Eqs.~\eqref{eq:sm-allspin-reduced} and~\eqref{eq:sm-allspin-gamma4}.


Using the definition of weak-nesting harmonic sum, \(S_{b,\boldsymbol c}(J)=\sum_{n=1}^J\frac{\operatorname{sgn}(b)^n}{n^{|b|}}S_{\boldsymbol c}(n)\), with \(S_\varnothing=1\), we abbreviate as \(h=S_1(J)\) and \(h_r=S_r(J)\). The zeroth moment is
\begin{equation}
\begin{aligned}
\beta_J^{(4)}={}&64R_8(J)+128\zeta_3R_5(J)+\zeta_5B_5(J)+384\zeta_3^2h^2+11760\zeta_7h,\\
B_5(J)={}&-640h^3+7040hh_2+1440h_3+9920hS_{-2}+2720S_{-3}-5440S_{-2,1}.
\end{aligned}
\label{eq:sm-allspin-reduced}
\end{equation}
where \(R_8(J)\) contains 436 weight-eight sums and \(R_5(J)\) contains 39 weight-five sums. Similarly, the first moment \(M^{(\ell)}_1(J)\) then yields the four-loop twist-two anomalous dimension \(\gamma_J^{(4)}\) after subtracting the lower-loop products \(\gamma_J^{(4)}=M^{(4)}_1(J)-(\beta_J^{(1)}\gamma_J^{(3)} + \beta_J^{(2)}\gamma_J^{(2)} + \beta_J^{(3)}\gamma_J^{(1)})\):
\begin{equation}\label{eq:sm-allspin-gamma4}
\begin{aligned}
\gamma_J^{(4)}={}&256\,\Gamma_7(J)
-256\,\zeta_3\,h\big(h_3-S_{-3}+2S_{-2,1}+2hS_{-2}\big)
-640\,\zeta_5\,h^2,\\
\gamma_J^{(4),\mathrm{wrap}}={}&256\,h^2\big(-h_5+S_{-5}+2S_{4,1}
-2S_{3,-2}+2S_{-2,-3}-4S_{-2,-2,1}
-2\zeta_3 S_{-2}-\tfrac52\zeta_5\big),
\end{aligned}
\end{equation}
where \(\Gamma_7(J)\) collects 183 weight-seven weak-nesting harmonic sums with integer coefficients.  Eq.~\eqref{eq:sm-allspin-gamma4} has been cross-checked against the integrability prediction \(\gamma_J^{(4),\mathrm{ABA}} + \gamma_J^{(4),\mathrm{wrap}}\) of Refs.~\cite{ref9,ref10}: \(\Gamma_7(J)\) reproduces the 184-sum asymptotic Bethe-ansatz table \(R_7^{\mathrm{ABA}}\) of Ref.~\cite{ref9} plus the six-term rational wrapping piece of Ref.~\cite{ref10}, while the \(\zeta_3\) and \(\zeta_5\) terms match the Beisert--Eden--Staudacher dressing-phase term \(-256\zeta_3 h(h_3-S_{-3}+2S_{-2,1})\)~\cite{ref9} and the wrapping terms \(-512\zeta_3 h^2 S_{-2} - 640\zeta_5 h^2\)~\cite{ref10}. At \(J=2\), Eq.~\eqref{eq:sm-allspin-gamma4} reproduces the Konishi anomalous dimension \(\gamma_K^{(4)}\) in Eq.~\eqref{eq:konishi-gamma}. At \(J=4,6,8\), it matches the prediction in Ref.~\cite{ref5}. All five moments, \(\beta_J^{(4)}\), \(f_J^{(4)}\), and \(\gamma_J^{(4)}\) are packaged in the ancillary file \texttt{FourLoopResults.wl} (and demonstrated in \texttt{UsageExample.wl}).

\begin{figure}[htbp]
\centering\includegraphics[width=.90\linewidth]{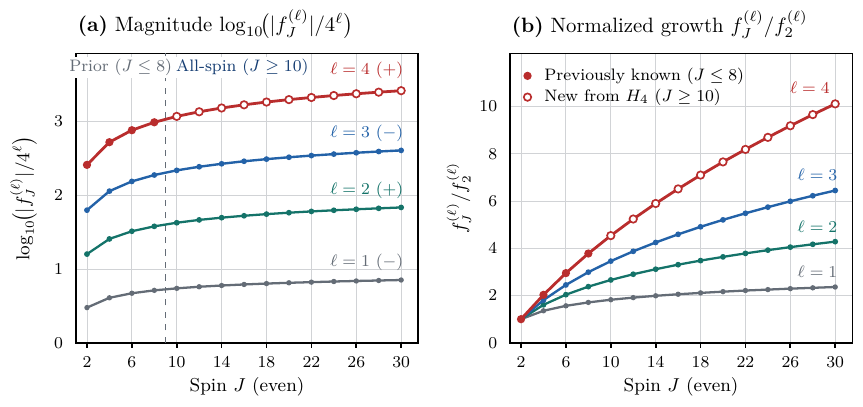}
\caption{Full twist-two structure-constant trajectories \(f_J^{(\ell)}\) (\(\ell=1,2,3,4\)) across even spins \(J = 2,4,\dots,30\) extracted loop by loop from the analytic light-cone correlators. \textbf{(a)}~Rescaled magnitude \(\log_{10}(|f_J^{(\ell)}|/4^\ell)\) in the \(\widehat a=4a\) expansion, with strictly alternating signs \((-1)^\ell f_J^{(\ell)}>0\). \textbf{(b)}~Normalized growth \(f_J^{(\ell)}/f_2^{(\ell)}\) relative to the Konishi operator (\(J=2\)), showing how the large-\(J\) logarithmic enhancement steepens with loop order (reaching \(f_{30}^{(4)}/f_2^{(4)}\approx 10.12\)). At four loops, filled circles mark previously known spins \(J=2,4,6,8\)~\cite{ref5}, while open circles display our all-spin determination from \(H_4\).}
\label{fig:fJ-trajectory}
\end{figure}

Finally, we compare the resulting one- through four-loop trajectories \(f_J^{(\ell)}\) across even spins \(J = 2,4,\dots,30\) in Figure~\ref{fig:fJ-trajectory}.
 

\needspace{8\baselineskip}
\section*{S4. The back-to-back energy correlation}

In this section, we show how to extract the contact term in the back-to-back limit of energy-energy correlation. We use \(\widehat a=4a\), \(\zeta=(1-\cos\chi)/2\), and normalize the EEC to
\(\int_0^1\mathcal E\,d\zeta=1/2\). To match the double-light-cone factorization of Ref.~\cite{ref15}, we choose R-symmetry polarization
\(y_1=y_4\), \(y_2=y_3\), and \(y_1\cdot y_2=1\). After stripping the common
normalization, the connected scalar has Born term \(1/2\) and loop
correction \(v\sum_\ell a^\ell H_\ell(u,v)\) \cite{ref2}.
Crossing absorbs the factor \(v\) into the change of cross ratios
\((u,v)\mapsto(u/v,1/v)\). In these variables the coefficient of
\(\widehat a^4\) is therefore \(H_4/256\).

Let \(C_4\) denote the constant in \(\log u,\log v\) of $H_{4}$ in the ordered double-light-cone limit $u\to 0$ followed by $v\to 0$. Only the \(L^0\) term of
Eq.~\eqref{eq:sm-lightcone-full} contributes. Its rational prefactors tend to one as
\(Y=1-v\to1\). Taking the constant term amounts to setting
\(H_1(Y)=-\log v\) to zero after shuffling off the initial 1's from each HPL
word. For instance, \(H_{101}=H_1H_{01}-2H_{011}\) gives
\(\operatorname{CT}H_{101}=-2H_{011}(1)=-2\zeta_3\). Here \(\operatorname{CT}\) denotes the constant independent of \(\log v\). Reducing the resulting multiple
zeta values by double-shuffle relations gives
\begin{equation}
 C_4=\frac{34042}{3}\zeta_8+680\zeta_3\zeta_5+280\zeta_2\zeta_3^2 .
 \label{eq:sm-eec-corner}
\end{equation}

In the double-light-cone regime, Ref.~\cite{ref15} shows that the constant part of the connected correlator factorizes as \(\tfrac12 \mathscr H(\widehat a)\,K(\widehat a)\), where \(\mathscr H(\widehat a)=1+\sum_{\ell\ge 1}\mathscr H_\ell\widehat a^\ell\) is the finite hard normalization of the back-to-back formula and \(K(\widehat a)\) is the Bessel-moment convolution controlled by the cusp and collinear anomalous dimensions \(\Gamma_{\rm cusp}(\widehat a)\) and \(\Gamma_{\rm col}(\widehat a)\):
\begin{equation}
 K=\left\langle e^{-\Gamma_{\rm cusp}\xi_1\xi_2/2
                   -\Gamma_{\rm col}(\xi_1+\xi_2)/2}\right\rangle ,
 \qquad
 \langle e^{s\xi_i}\rangle=e^{2\gamma_Es}\Gamma(1+s)^2 .
 \label{eq:sm-eec-kernel}
\end{equation}
The two Bessel moments factorize and their first moments $\langle\xi_{i}\rangle$ vanish. Hence only the
anomalous dimensions through three loops enter \(K_4\).
Writing \(K_\ell=[\widehat a^\ell]K\), expansion gives
\(K_1=0\), \(K_2=5\zeta_4/4\),
\(K_3=-35\zeta_6/16-\zeta_3^2/3\) and
\(K_4=329\zeta_8/32+\zeta_2\zeta_3^2/8\).
With \(\mathscr H_1=-\zeta_2\) and \(\mathscr H_2=5\zeta_4\),
matching the fourth-order constant gives
\begin{equation}
 \mathscr H_4=\frac{C_4}{128}
 -\mathscr H_2K_2-\mathscr H_1K_3-K_4
 =\frac{C_4}{128}-\frac{679}{32}\zeta_8-\frac{11}{24}\zeta_2\zeta_3^2 .
 \label{eq:sm-eec-hard}
\end{equation}

For the contact term we use the resummed endpoint prescription of
Ref.~\cite{ref16} and plus distributions on \([0,1]\).
Writing \(y=1-\zeta\), the regulated Bessel transform is proportional to
\(\eta y^{\eta-1}=\delta(y)+\eta[1/y]_++O(\eta^2)\).
The coefficient of \(\delta(y)\) is
\begin{equation}
 c_1(\widehat a)=\left.\frac{\mathscr H}{4}
 e^{-\Gamma_{\rm cusp}\partial_\eta^2/2+\Gamma_{\rm col}\partial_\eta}
 \frac{e^{-2\gamma_E\eta}\Gamma(1-\eta)}{\Gamma(1+\eta)}\right|_{\eta=0},
 \qquad
 c_1^{(4)}=\frac{\mathscr H_4}{4}+\frac72\zeta_3\zeta_5
                 +\frac{17}{24}\zeta_2\zeta_3^2 .
 \label{eq:sm-eec-contact}
\end{equation}
The last two terms include the product of \(\mathscr H_1\) with the cubic
coefficient \(-\zeta_3^2/3\) of the differentiated gamma-function ratio.
Inserting Eqs.~\eqref{eq:sm-eec-corner} and \eqref{eq:sm-eec-hard}
yields both coefficients in Eq.~\eqref{eq:eec-endpoint}.

Our four-loop correlator also reproduces all leading-power back-to-back logarithms~\cite{ref15,ref16,ref17} as well as the four highest logarithms at both leading and next-to-leading power in the planar limit of Ref.~\cite{refImpactNLP}, while also fixing the remaining lower logarithms \(L_y^3,L_y^2,L_y^1\) at next-to-leading power directly from \(H_4\). Writing \(L_y:=\log y\) for \(y=1-\zeta>0\) and expanding \(\mathcal E^{(4)} = A_4(L_y)/y + B_4(L_y) + O(y)\), we obtain
\begin{equation}\label{eq:sm-back-nlp}
    \begin{aligned}
 A_4(L_y)&={\color{knownblue}\frac{L_y^7}{192}+\frac{5\pi^2}{384}L_y^5+\frac{95\zeta_3}{192}L_y^4
         +\frac{29\pi^4}{1920}L_y^3
         +\left(\frac{67\pi^2\zeta_3}{192}+\frac{69\zeta_5}{16}\right)L_y^2}\\
         &\quad{\color{knownblue}
         +\left(\frac{367\pi^6}{48384}+\frac{97\zeta_3^2}{32}\right)L_y
         +\frac{187\pi^4\zeta_3}{5760}+\frac{95\pi^2\zeta_5}{192}+\frac{785\zeta_7}{128}},\\
 B_4(L_y)&={\color{knownblue}\frac{L_y^7}{168}+\frac{23L_y^6}{1152}
         +\frac{6+17\pi^2}{960}L_y^5
         +\frac{-36+101\pi^2+1380\zeta_3}{2304}L_y^4}
         +\left(\frac{19}{192}+\frac{\pi^2}{144}+\frac{113\pi^4}{4320}+\frac{19\zeta_3}{16}\right)L_y^3\\
         &\quad+\left(-\frac{15}{64}-\frac{\pi^2}{64}+\frac{211\pi^4}{5760}+\frac{5\zeta_3}{32}+\frac{61\pi^2\zeta_3}{128}+\frac{653\zeta_5}{128}\right)L_y^2\\
         &\quad+\left(\frac{45}{32}+\frac{19\pi^2}{192}+\frac{37\pi^4}{2880}+\frac{365\pi^6}{16128}-\frac{\zeta_3}{16}+\frac{83\pi^2\zeta_3}{192}+\frac{31\zeta_3^2}{8}+\frac{303\zeta_5}{64}\right)L_y+O(L_y^0).
\end{aligned}
\end{equation}
Here {\color{knownblue}blue} marks terms known from the literature, whereas the three lower subleading-power logarithms \(L_y^3,L_y^2,L_y^1\) shown in black are new four-loop predictions determined directly from \(H_4\).

\needspace{8\baselineskip}
\section*{S5. Energy correlations at separated detectors}
For \(0<\zeta<1\) we use the density per unit \(\cos\chi\) of Ref.~\cite{ref14}, with \(\zeta=(1-\cos\chi)/2\). In this convention the full distribution, including its endpoint terms, integrates to \(1/2\) with measure \(d\zeta\), as in Sec.~S4. The open-angle coefficient in Eq.~\eqref{eq:angular-eec} and the contact coefficient in Eq.~\eqref{eq:eec-endpoint} thus have the same normalization. We first present known two- and three-loop results in the literature and then give the new result at four loops. They are used to generate Fig.~\ref{fig:eec}.

\paragraph*{Two- and three-loop benchmarks.}
Write \(F_\ell(\zeta):=4\zeta^2(1-\zeta)\mathcal E^{(\ell)}(\zeta)\). The one-loop box fixes the normalization, \(F_1(\zeta)=-\log(1-\zeta)\).
Set \(r=\sqrt\zeta\), \(p=\log(1-\zeta)\), \(s=\log[(1+r)/(1-r)]\). The two functions in \(F_2=(1-\zeta)f_2+f_3\) are given by Belitsky et al.~\cite{ref30}:
\begin{equation}
\begin{aligned}
f_2={}&4r\left[\operatorname{Li}_2(-r)-\operatorname{Li}_2(r)+\tfrac12s\log\zeta\right]
 +(1+\zeta)\left[2\operatorname{Li}_2(\zeta)+p^2\right]+2p(\log\zeta-p)+\tfrac{\pi^2}{3}\zeta,\\
4 f_3={}&(1-\zeta)(1+2\zeta)\left[s^2(p-\log\zeta)-8\operatorname{Li}_3\!\left(\frac{r}{r-1}\right)-8\operatorname{Li}_3\!\left(\frac{r}{r+1}\right)\right]
 -4(\zeta-4)\operatorname{Li}_3(\zeta)\\
 &+6(3+3\zeta-4\zeta^2)\operatorname{Li}_3\!\left(\frac{\zeta}{\zeta-1}\right)
 -2\zeta(1+4\zeta)\zeta_3
 +2\left[2(2\zeta^2-\zeta-2)p+\zeta(3-4\zeta)\log\zeta\right]\operatorname{Li}_2(\zeta)\\
 &+\tfrac13p^2\left[4(3\zeta^2-2\zeta-1)p+3\zeta(3-4\zeta)\log\zeta\right]
 +\tfrac{\pi^2}{3}\left[2\zeta^2\log\zeta-(2\zeta^2+\zeta-2)p\right].
\end{aligned}
\label{eq:sm-two-loop}
\end{equation}
Here \(\operatorname{Li}_n\) denotes a classical polylogarithm. At three loops we use the representation of Henn et al.~\cite{ref14}. 
With \(D=t(\zeta-\bar z)+(1-\zeta)\bar z\) and \(z=\zeta t(t-\bar z)/D\), it reads
\begin{equation}
 F_3(\zeta)=f_{\rm HPL}(\zeta)+(\zeta-1)\int_0^1d\bar z\int_0^{\bar z}\frac{dt}{D}
 \left[\frac{z\bar z P_1^{(3)}(z,\bar z)}{1-z-\bar z}
 +\frac{z^2\bar z P_2^{(3)}(z,\bar z)}{(1-z)^2(1-z\bar z)}\right].
\label{eq:sm-three-loop}
\end{equation}
The harmonic-polylogarithm function \(f_{\rm HPL}\) and the weight-three functions \(P^{(3)}_1,P^{(3)}_2\) are those of Ref.~\cite{ref14}. The superscript distinguishes them from the four-loop basis functions in Sec.~S1. 

\paragraph*{From the BHKSZ dispersion relation to the tilted four-loop contour.}
For each integral entry write \(T_r=\sum_i\mathfrak l_{ri}P_i\), with \(\mathfrak l_{ri}\) its rational or algebraic leading singularities. Define \(w_r=24\sigma_r/h_r\) and \(c_i=\sum_r w_r\mathfrak l_{ri}\). In the notation \(\Pi=\mathscr S/6\) of Eq.~\eqref{eq:4}, the correlator that enters the detector transform is
\[
 \frac{H_4}{256}=\frac{1}{256}\Pi\!\left[\sum_{i=1}^{43}c_iP_i+24vI_{26}\right].
\]
We have reorganized the expression of $H_4$ in~\eqref{eq:2} according to the functions involved.

To convert \(H_4/256\) into Eq.~\eqref{eq:angular-eec}, we use the BHKSZ dispersion representation~\cite{ref28}. Writing \(S_4(A,B) := -\operatorname{Disc}_{u=-A}\operatorname{Disc}_{v=-B}(H_4/256)\) for the double spectral density on \(u=-A<0\), \(v=-B<0\), the dispersion formula expresses \(F_4(\zeta)\) as the discontinuity of an auxiliary analytic function at \(\gamma = -h := -(1-\zeta)/\zeta < 0\):
\begin{equation}
     F_4(\zeta) = 32\pi^2 h\operatorname{Disc}_{\gamma=-h}\!\left[
 \frac{1}{16\pi^5}\int_0^\infty\frac{dA}{A}\int_0^\infty\frac{dB}{B}\,S_4(A,B)
 \left(\frac{1}{\sqrt{\gamma+c_+}\sqrt{\gamma+c_-}} - \frac{1}{\gamma+A} - \frac{1}{\gamma+B} + \frac{1}{\gamma}\right)\right],
\end{equation}
with $c_\pm := (\sqrt A \pm \sqrt B)^2$. All singularities of the dispersion kernel sit on \(\operatorname{Re}\gamma \le 0\). Applying \(\operatorname{Disc}_{\gamma=-h}\) (\(h>0\)) linearly to each term skips the contact pole \(1/\gamma\) (supported only at \(h=0\), giving \(c_1^{(4)}\delta(1-\zeta)\)), converts the two simple poles \(-\frac{1}{\gamma+A}-\frac{1}{\gamma+B}\) into \(\pi[\delta(A-h)+\delta(B-h)]\), and collapses the branch cut \([-c_+,-c_-]\) onto the angular average. Introducing the {single} dimensionless ratio \(t:=\sqrt{B/A}\in(0,\infty)\) across all three terms gives \(B=ht^2\) when \(A=h\) and \(A=h/t^2\) when \(B=h\), guaranteeing pointwise UV/IR cancellation at \(t\to 0\) and \(t\to\infty\). For example, when $t\to 0$, $A\gg B$ and $c_{\pm}\to A$, the cancellation in the integrand regulates the integral. Finally, the crossing symmetry \(S_4(A,B)=S_4(B,A)\) folds \(\int_0^\infty dt/t = 2\int_0^1 dt/t\) to yield Eq.~\eqref{eq:angular-eec}.

To evaluate the unfolded integrand safely without crossing branch cuts on \(S_4\), we pass to the homogeneous scale function on positive Euclidean opposite-pair distance scales \((X_0,X_1,X_2)\):
\[
 \mathcal H(X_0,X_1,X_2)=\frac{1}{256X_0^2}\,
 H_4\!\left((X_1/X_0)^2,(X_2/X_0)^2\right).
\]
Here \(H_4\) includes the three polylogarithmic seeds and the elliptic orbit in Eq.~\eqref{eq:2}. \(\mathcal H(X_0,X_1,X_2)\) is homogeneous of degree \(-2\) and totally \(S_3\)-symmetric in \((X_0,X_1,X_2)\). Putting \(p_\sigma=i\sigma\sqrt h\) (\(\sigma,\tau=\pm 1\)) and tilting the radial variable into the complex plane via
\[
 t_\sigma=x\!\left(1+i\sigma\frac{\sqrt{1+2x\cos\phi+x^2}}{100(1+h)(1+x)}\right),\qquad
 y=1+2t_\sigma\cos\phi+t_\sigma^2,\qquad \operatorname{Re}\sqrt y>0 .
\]
keeps all three complex scales \((1,p_\sigma,p_\tau t_\sigma)\) and \((\sqrt y,p_\sigma,p_\tau t_\sigma)\) inside a common open half-plane, ensuring no Schwinger denominator can vanish and fixing the analytic continuation directly from the Euclidean graphs. Before folding by crossing, Eq.~\eqref{eq:angular-eec} becomes
\begin{equation}
\begin{aligned}
 F_4(\zeta)={}&\frac1{\pi^3}\sum_{\sigma,\tau=\pm1}\sigma\tau
 \int_0^\pi d\phi\int_0^\infty dx\,\frac{\partial_xt_\sigma}{t_\sigma}
 \left[\mathcal H(1,p_\sigma,p_\tau t_\sigma)+\mathcal H(1,p_\sigma/t_\sigma,p_\tau)
       -y\mathcal H(\sqrt y,p_\sigma,p_\tau t_\sigma)\right].
\end{aligned}
\label{eq:sm-detector-contour}
\end{equation}
The signed sum takes one half-difference on each cut, and reversing both signs gives the complex conjugate, so the result is real. The deformation keeps the three graph scales in a common open half-plane, so the continuation is fixed by the Euclidean graph. 

For the polylogarithmic part, crossing allows us to restrict to the real chamber \(u=-A,v=-B\) with \(0<A<B\), whose two roots satisfy \(z<0\) and \(\bar z>1\). Extracting the logarithms at \(z=0\) and \(\bar z=1\) isolates the discontinuities as \(\pm i\pi\) shifts in \(\log(-z)\) and \(\log(\bar z-1)\) on the respective lips. We integrate the subtracted real boundary and check it at finite deformation, retaining the unit-circle segment when folding the deformed contour. At \(120^\circ\) these evaluations give \(6.41465\) and \(6.41463\) in \(\mathcal E^{(4)}\) units.

For the elliptic part, we first continue $\mathcal{K}_{7}(f_{i}(z),f_{i}(\bar{z}))$ across the three crossing maps $f_{i}(x)=x,1-x,x/(x-1)$ on the chamber $u=-A,v=-B$, with $\Delta(A,B):=\sqrt{1+2(A+B)+(A-B)^2}$. Taking the double discontinuity like what was done for the polylogarithmic part, we arrive at
\begin{equation}
    K_{i}(A,B)=\frac{1}{4}\sum_{\sigma,\tau=\pm 1}\sigma\tau P_{i}\big(\log(-z)+i\sigma\pi,\log(\bar{z}-1)+i\tau\pi\big).
\end{equation}
Here $P_{i}$ are the functions we get after taking the double discontinuity of the three images of $\mathcal{K}_{7}$, which are polylogarithms with weight at most five. Then we integrate the kernel along $(s^2A,sB)$ from $s=0$ to $s=1$ to get the full elliptic integral back. The boundary is fixed by the property $Q(s^2A,sB)\to 0$ when $s\to 0$. Note that $\Delta(A,B)>0$ does not change sign in the chamber along the integration path, so in the above operation the double discontinuity directly acts on the kernel $\mathcal{K}_{7}$ of the elliptic integral in Eq.~\eqref{eq:3}. Summing all three images gives the elliptic contribution in function $S_{4}(A,B)$
\begin{equation}\label{eq:sm-orbit-cut}
    \begin{aligned}
   S_{\rm elliptic}(A,B)=-\frac{1}{32\Delta(A,B)}\int_0^1 ds\,\bigg[
   &\frac{B K_1(As^2,Bs)}{\Delta(As^2,Bs)}
    +\frac{A K_2(As,Bs^2)}{\Delta(As,Bs^2)}
    -\frac{K_3(As,B/s)}{s\,\Delta(As,B/s)}\bigg].
  \end{aligned}
\end{equation}
The explicit expressions for the kernels $K_{i}$ above (together with their arbitrary-precision numerical evaluators) are included in the ancillary package \texttt{FourLoopResults.wl}.

\begin{figure}[htbp]
\centering\includegraphics[width=.88\linewidth]{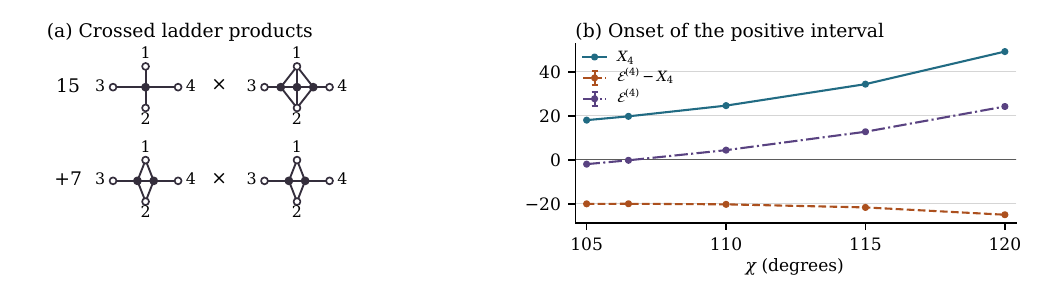}
\caption{Crossed ladder products and the rise of the four-loop EEC. (a) The box times the three-loop ladder and the square of the two-loop ladder, with their relative weights. Filled vertices are integrated and equal external labels denote the same point. (b) Crossed contribution \(X_4\), its complement and their sum at five detector angles. The bars show one sampling standard error.}
\label{fig:crossed-eec}
\end{figure}

\paragraph*{The origin of the positive interval.}
The four-loop coefficient $\mathcal{E}^{(4)}$ crosses zero at \(106.687^\circ\) and \(160.545^\circ\) and is positive between them. We try to analyze the reason for such a positive bump from the contribution of diagrams. At \(120^\circ\) the crossed ladder products contribute \(+49.16\), outweighing the \(-24.96\) from all remaining terms [Fig.~\ref{fig:crossed-eec}]. We can trace the rise to the angular dependence of the same labeling at successive loop orders.

Let \(X_\ell\) denote the detector contribution from the \(w:(u,v)\mapsto(v,u)\) labeling of the \(v\)-dressed ladder products, and write \(L_j^w\) for the \(j\)-loop ladder in this labeling. In the \(\widehat a\) convention the corresponding terms in the reduced correlator at two, three, and four loops are, respectively,
\[
 \frac{u}{32}(L_1^w)^2,\qquad -\frac{u}{32}L_1^w L_2^w,\qquad
 \frac{u}{768}\big[15L_1^w L_3^w+7(L_2^w)^2\big].
\]
The detector projection multiplies each term by \(u/v\). The resulting \(u^2\) supplies \([\zeta/(1-\zeta)]^2\), leaving \(X_\ell\) proportional to \((1-\zeta)^{-3}\) times a signed detector integral. Between \(105^\circ\) and \(120^\circ\) the common angular factor grows by \(3.26\). The two-loop integral falls fast enough that \(X_2\) decreases from \(0.642\) to \(0.362\). At three loops \(X_3\) becomes more negative, going from \(-6.190\) to \(-12.483\). At four loops the signed integral is positive and falls only slowly, so \(X_4\) increases from \(18.02\) to \(49.16\). Near \(180^\circ\) the negative leading term \(-\log^7[1/(1-\zeta)]/[192(1-\zeta)]\) fixes the negative sign as \(\chi\to180^\circ\) for separated detectors~\cite{ref15}.

\paragraph*{Numerical checks.}
At \(120^\circ\) (\(\zeta=3/4\)), where \(\mathcal E^{(2)}=-7.112\) and \(\mathcal E^{(3)}=10.461\), the ordinary and elliptic spectral discontinuities sum to \(6.41465+17.78639=24.20105\). Refining quadrature orders in both sectors yields the convergent sequence \(24.20104515\), \(24.20104597\), and \(24.20104616\). Deterministic root-finding on the analytic spectral integral fixes the two sign changes to \(106.686932^\circ\) and \(160.545236^\circ\) (with coarse-to-fine quadrature shifts of \(4.6\times 10^{-6\,\circ}\) and \(1.9\times 10^{-7\,\circ}\)). At \(179^\circ\), the deterministic integral evaluates to \(-5.454280\times 10^8\), differing from the leading-power back-to-back prediction~\cite{ref15} by \(0.0062\%\) (and from the seven-logarithm subleading expansion Eq.~\eqref{eq:sm-back-nlp} by \(0.00002\%\)).

\needspace{9\baselineskip}
\paragraph*{The collinear limit.}
The light-cone expansion of the signed four-loop graph sum in Eq.~\eqref{eq:2} reproduces all four forward singular coefficients of the energy correlator~\cite{ref16}. We give the projection here since it also identifies which part of the Euclidean correlator the collinear limit measures.

Write \(L=\log\zeta\). Supersymmetry relates the twist-two trajectory at detector spin three to the scalar trajectory at \(J=1\)~\cite{refDMZ,ref15}. We use superscript \(+\) to denote continuation from positive even scalar spin and abbreviate \(\gamma=\gamma^+_1(a)\) and \(f=f^+_1(a)\) for the dimension shift and tree-normalized squared coupling of Eq.~\eqref{eq:9}. The light-ray projection~\cite{ref15}, 
gives the leading power at \(\zeta>0\),
\begin{equation}
 4\zeta\,\mathcal E_{\rm coll}=
 \frac{f}{2}\,\gamma e^{\gamma L/2}
 \frac{\Gamma(2+\gamma)}
 {\Gamma(1+\gamma/2)^2\Gamma(2+\gamma/2)\Gamma(1-\gamma/2)},
 \label{eq:sm-collinear-kernel}
\end{equation}
where \(f/2 = C_1^{(0)}f\) since the tree-level spin-one OPE coefficient is \(C_1^{(0)}=(1!)^2/2!=1/2\).
We apply this kernel to the four-loop correlator. In the notation of Sec.~S3, \(f=\beta_1^+G_1(\gamma)\) and \(G_1(\gamma)=(1+\gamma/2)/(1+\gamma)\). This cancels the rational factors in the gamma functions. The remaining ratio is \(\Gamma(1+\gamma)/[\Gamma(1+\gamma/2)^3\Gamma(1-\gamma/2)]=1-\zeta_3\gamma^3/4+O(\gamma^4)\). With \(M_m^+(1)=[a^4](\beta\gamma^m)^+_{J=1}\) as in Eq.~\eqref{eq:sm-proj}, the coefficient of \(\widehat a^4=(4a)^4\) is
\begin{equation}
 4\zeta\,\mathcal E^{(4)}_{\rm coll}=
 \frac{1}{2\cdot4^4}\left[
 M_1^+(1)+\frac L2 M_2^+(1)+\frac{L^2}{8}M_3^+(1)
 +\left(\frac{L^3}{48}-\frac{\zeta_3}{4}\right)M_4^+(1)\right].
 \label{eq:sm-four-moments}
\end{equation}
Since Eq.~\eqref{eq:sm-collinear-kernel} contains an explicit overall factor of \(\gamma=O(\widehat a)\), the four-loop squared coupling \(f_1^{(4)}\) drops out completely.

We obtain these four logarithmic coefficients directly from what we have done for the general even spin in Eq.~\eqref{eq:sm-ope-gen}, which gives \(F_m(t)=\sum_{J\geq0}M_m(J)t^J\) for each \(m=1,\ldots,4\). It is free of spin $J$ and even in $t$.
To continue the moments, write the even sequence as the Mellin moments of a distribution \(\rho_m(x)\) on \(0\leq x\leq1\), so that 
\begin{equation}
    M_{m}(J)=\int_{0}^{1}\rho_{m}x^{J}dx, \quad F_m(t)=\int_{0}^{1}\rho_{m}\frac{dx}{1-t^2x^2}:=\langle\rho_{m},(1-t^2x^2)^{-1}\rangle.
\end{equation}
This is the positive-signature Mellin continuation of the harmonic sums obtained in Sec.~S3. The spin-one moment corresponds to inserting the weight \(x\), $M_{m}^{+}(1)=\langle\rho_m,x\rangle$. Using \(\frac{2}{\pi}\int_0^\infty [1-(1+x^2 y^2)^{-1}]\,dy/y^2= x\) gives
\begin{equation}
 M_m^+(1)=\frac{2}{\pi}\int_0^\infty
       \frac{F_m(0)-F_m(iy)}{y^2}\,dy=\frac{2i}{\pi}\int_0^{i\infty}
       \frac{F_m(0)-F_m(t)}{t^2}\,dt \xrightarrow[\mathrm{path}]{\mathrm{rotate}}\frac{2i}{\pi}\int_{0+i0^+}^{i\infty+i0^+}
       \frac{F_m(0)-F_m(t)}{t^2}\,dt.
 \label{eq:sm-even-continuation}
\end{equation}
Evenness makes the integrand regular at the origin. We rotate the contour to the upper lip of the positive real axis and split the iterated integrals at \(t=1\) which is a singular point. On the upper semicircle the integral of \(dt/(t-1)\) is \(-i\pi\). Inverting \(t\) on the remaining segment reduces both segments to iterated integrals on \([0,1]\) with letters \(0,1,-1\). Their exact period reduction gives, for example, \(M_4^+(1)/256=16\) and \(M_3^+(1)/256=4\pi^2-12\zeta_3-56\). Substituting all four graph moments in Eq.~\eqref{eq:sm-four-moments} gives
\begin{equation}
\begin{aligned}
4\zeta\,\mathcal E^{(4)}_{\rm coll}(\zeta)
={}&\frac{L^3}{6}
 +\frac{\pi^2-3\zeta_3-14}{4}L^2
 +\left(31-\frac{17\pi^2}{6}+\frac{\pi^4}{15}
 -\frac{\pi^2\zeta_3}{6}+\frac{\zeta_3^2}{4}+3\zeta_5\right)L\\
 &-111+\frac{65\pi^2}{6}-\frac{3\pi^4}{16}-\frac{389\pi^6}{30240}
 +10\zeta_3-2\pi^2\zeta_3-\frac{3\pi^4\zeta_3}{160}
 +3\zeta_3^2+20\zeta_5+\frac{\pi^2\zeta_5}{12}-\frac{69\zeta_7}{16}.
\end{aligned}
\label{eq:sm-collinear}
\end{equation}
Each coefficient equals the corresponding coefficient of the forward plus distributions in Ref.~\cite{ref16}. 


\begin{thebibliography}{99}
\bibitem{ref2} M. S. Costa, J. Drummond, V. Gonçalves, and J. Penedones, ``The role of leading twist operators in the Regge and Lorentzian OPE limits,'' JHEP \textbf{04} (2014) 094, \href{https://arxiv.org/abs/1311.4886}{arXiv:1311.4886}.
\bibitem{ref28} A. V. Belitsky, S. Hohenegger, G. P. Korchemsky, E. Sokatchev, and A. Zhiboedov, ``From correlation functions to event shapes,'' Nucl. Phys. B \textbf{884}, 305 (2014), \href{https://arxiv.org/abs/1309.0769}{arXiv:1309.0769}.
\bibitem{ref29} A. V. Belitsky, S. Hohenegger, G. P. Korchemsky, E. Sokatchev, and A. Zhiboedov, ``Event shapes in N=4 super-Yang--Mills theory,'' Nucl. Phys. B \textbf{884}, 206 (2014), \href{https://arxiv.org/abs/1309.1424}{arXiv:1309.1424}.
\bibitem{ref1} B. Eden, P. Heslop, G. P. Korchemsky, and E. Sokatchev, ``Constructing the correlation function of four stress-tensor multiplets and the four-particle amplitude in N=4 SYM,'' Nucl. Phys. B \textbf{862}, 450 (2012), \href{https://arxiv.org/abs/1201.5329}{arXiv:1201.5329}.
\bibitem{ref19} B. Eden, P. Heslop, G. P. Korchemsky, and E. Sokatchev, ``Hidden symmetry of four-point correlation functions and amplitudes in N=4 SYM,'' Nucl. Phys. B \textbf{862}, 193 (2012), \href{https://arxiv.org/abs/1108.3557}{arXiv:1108.3557}.
\bibitem{ref25} J. L. Bourjaily, P. Heslop, and V.-V. Tran, ``Amplitudes and correlators to ten loops using simple, graphical bootstraps,'' JHEP \textbf{11} (2016) 125, \href{https://arxiv.org/abs/1609.00007}{arXiv:1609.00007}.
\bibitem{ref26} S. He, C. Shi, Y. Tang, and Y.-Q. Zhang, ``The cusp limit of correlators and a new graphical bootstrap for correlators/amplitudes to eleven loops,'' JHEP \textbf{03} (2025) 192, \href{https://arxiv.org/abs/2410.09859}{arXiv:2410.09859}.
\bibitem{ref27} J. L. Bourjaily, S. He, C. Shi, and Y. Tang, ``Four-point correlator of planar supersymmetric Yang--Mills theory at twelve loops,'' Phys. Rev. D \textbf{112}, 126029 (2025), \href{https://arxiv.org/abs/2503.15593}{arXiv:2503.15593}.
\bibitem{ref32} S. Caron-Huot and F. Coronado, ``Ten dimensional symmetry of N=4 SYM correlators,'' JHEP \textbf{03} (2022) 151, \href{https://arxiv.org/abs/2106.03892}{arXiv:2106.03892}.
\bibitem{ref20} J. Drummond, C. Duhr, B. Eden, P. Heslop, J. Pennington, and V. A. Smirnov, ``Leading singularities and off-shell conformal integrals,'' JHEP \textbf{08} (2013) 133, \href{https://arxiv.org/abs/1303.6909}{arXiv:1303.6909}.
\bibitem{ref21} B. Eden and V. A. Smirnov, ``Evaluating four-loop conformal Feynman integrals by D-dimensional differential equations,'' JHEP \textbf{10} (2016) 115, \href{https://arxiv.org/abs/1607.06427}{arXiv:1607.06427}.
\bibitem{ref22} O. Schnetz, ``Graphical functions and single-valued multiple polylogarithms,'' Commun. Number Theory Phys. \textbf{8}, 589 (2014), \href{https://arxiv.org/abs/1302.6445}{arXiv:1302.6445}.
\bibitem{ref6} O. Schnetz, ``Generalized single-valued hyperlogarithms,'' \href{https://arxiv.org/abs/2111.11246}{arXiv:2111.11246}.
\bibitem{refDrummond} J. M. Drummond, ``Generalised ladders and single-valued polylogarithms,'' JHEP \textbf{02} (2013) 092, \href{https://arxiv.org/abs/1207.3824}{arXiv:1207.3824}.
\bibitem{ref23} S. He, X. Jiang, J. Liu, and Y.-Q. Zhang, ``Notes on conformal integrals: Coulomb branch amplitudes, magic identities, and bootstrap,'' Phys. Rev. D \textbf{112}, 076012 (2025), \href{https://arxiv.org/abs/2502.08871}{arXiv:2502.08871}.
\bibitem{refJiang} X. Jiang, ``Notes on the bootstrap of four-point conformal integrals,'' \href{https://arxiv.org/abs/2607.11645v2}{arXiv:2607.11645v2}.
\bibitem{ref31} M. Borinsky and O. Schnetz, ``Recursive computation of Feynman periods,'' JHEP \textbf{08} (2022) 291, \href{https://arxiv.org/abs/2206.10460}{arXiv:2206.10460}.
\bibitem{refFishnet} N. Gromov, V. Kazakov, and G. Korchemsky, ``Exact correlation functions in conformal fishnet theory,'' JHEP \textbf{08} (2019) 123, \href{https://arxiv.org/pdf/1808.02688v1\#page=38}{arXiv:1808.02688v1, PDF p.~38, Sec.~6.3}.
\bibitem{ref4} S. He, Y.-t. Huang, and C.-K. Kuo, ``Leading singularities and chambers of Correlahedron,'' JHEP \textbf{03} (2026) 071, \href{https://arxiv.org/abs/2505.09808}{arXiv:2505.09808}.
\bibitem{ref8} B. Eden, ``Three-loop universal structure constants in N=4 susy Yang--Mills theory,'' \href{https://arxiv.org/abs/1207.3112}{arXiv:1207.3112} (2012).
\bibitem{ref5} B. Eden and F. Paul, ``Half-BPS half-BPS twist two at four loops in N=4 SYM,'' \href{https://arxiv.org/abs/1608.04222}{arXiv:1608.04222} (2016).
\bibitem{ref13} V. Gonçalves, ``Extracting OPE coefficient of Konishi at four loops,'' JHEP \textbf{03} (2017) 079, \href{https://arxiv.org/abs/1607.02195}{arXiv:1607.02195}.
\bibitem{refCGGP} D. Chicherin, A. Georgoudis, V. Gonçalves, and R. Pereira, ``All five-loop planar four-point functions of half-BPS operators in N=4 SYM,'' JHEP \textbf{11} (2018) 069, \href{https://arxiv.org/abs/1809.00551}{arXiv:1809.00551}.
\bibitem{refBGS} B. Basso, A. Georgoudis, and A. Klemenchuk Sueiro, ``Structure constants of short operators in planar N=4 supersymmetric Yang--Mills theory,'' Phys. Rev. Lett. \textbf{130}, 131603 (2023), \href{https://arxiv.org/abs/2207.01315}{arXiv:2207.01315}.
\bibitem{ref30} A. V. Belitsky, S. Hohenegger, G. P. Korchemsky, E. Sokatchev, and A. Zhiboedov, ``Energy-energy correlations in N=4 supersymmetric Yang--Mills theory,'' Phys. Rev. Lett. \textbf{112}, 071601 (2014), \href{https://arxiv.org/abs/1311.6800}{arXiv:1311.6800}.
\bibitem{ref14} J. M. Henn, E. Sokatchev, K. Yan, and A. Zhiboedov, ``Energy-energy correlation in N=4 super Yang--Mills theory at next-to-next-to-leading order,'' Phys. Rev. D \textbf{100}, 036010 (2019), \href{https://arxiv.org/abs/1903.05314v4}{arXiv:1903.05314v4}.
\bibitem{ref18} X. Jiang, Bootstrap methods and individual conformal integrals, \href{https://github.com/windfolgen/svbwalkthrough}{\texttt{github.com/windfolgen/svbwalkthrough}}, including \href{https://github.com/windfolgen/svbwalkthrough/blob/872126cbc55d780df9eb7eddad7a760351479380/docs/4_loop_integrals_section_4.pdf}{Table~4 and the integral definitions}.
\bibitem{ref16} M. Koloğlu, P. Kravchuk, D. Simmons-Duffin, and A. Zhiboedov, ``The light-ray OPE and conformal colliders,'' JHEP \textbf{01} (2021) 128, \href{https://arxiv.org/abs/1905.01311v4}{arXiv:1905.01311v4}.
\bibitem{ref11} M. Hogervorst and S. Rychkov, ``Radial coordinates for conformal blocks,'' Phys. Rev. D \textbf{87}, 106004 (2013), \href{https://arxiv.org/abs/1303.1111}{arXiv:1303.1111}.
\bibitem{ref12} M. Hogervorst, H. Osborn, and S. Rychkov, ``Diagonal limit for conformal blocks in d dimensions,'' JHEP \textbf{08} (2013) 014, \href{https://arxiv.org/abs/1305.1321}{arXiv:1305.1321}.
\bibitem{refFiam} F. Fiamberti, A. Santambrogio, C. Sieg, and D. Zanon, ``Anomalous dimension with wrapping at four loops in N=4 SYM,'' Nucl. Phys. B \textbf{805}, 231 (2008), \href{https://arxiv.org/abs/0806.2095v2}{arXiv:0806.2095v2}.
\bibitem{refVeli} V. N. Velizhanin, ``The Four-Loop Konishi in N=4 SYM,'' JETP Lett. \textbf{89}, 6 (2009), \href{https://arxiv.org/abs/0808.3832v3}{arXiv:0808.3832v3}.
\bibitem{refKonishi} Z. Bajnok and R. A. Janik, ``Four-loop perturbative Konishi from strings and finite size effects for multiparticle states,'' Nucl. Phys. B \textbf{807}, 625 (2009), \href{https://arxiv.org/pdf/0807.0399v4\#page=25}{arXiv:0807.0399v4, PDF p.~25, Eq.~(73)}.
\bibitem{ref7} B. Basso, V. Gonçalves, and S. Komatsu, ``Structure constants at wrapping order,'' JHEP \textbf{05} (2017) 124, \href{https://arxiv.org/abs/1702.02154}{arXiv:1702.02154}.
\bibitem{ref9} A. V. Kotikov, L. N. Lipatov, A. Rej, M. Staudacher, and V. N. Velizhanin, ``Dressing and Wrapping,'' J. Stat. Mech. (2007) P10003, \href{https://arxiv.org/abs/0704.3586}{arXiv:0704.3586}.
\bibitem{ref10} Z. Bajnok, R. A. Janik, and T. Łukowski, ``Four loop twist two, BFKL, wrapping and strings,'' Nucl. Phys. B \textbf{816}, 376 (2009), \href{https://arxiv.org/abs/0811.4448}{arXiv:0811.4448}.
\bibitem{Marboe:2016igj}
C.~Marboe and V.~Velizhanin,
``Twist-2 at seven loops in planar $\mathcal{N}=4$ SYM theory: full result and analytic properties,''
\href{https://doi.org/10.1007/JHEP11(2016)013}{JHEP \textbf{11} (2016) 013}.
\bibitem{refBasham} C. L. Basham, L. S. Brown, S. D. Ellis, and S. T. Love, ``Energy correlations in electron-positron annihilation: Testing quantum chromodynamics,'' \href{https://doi.org/10.1103/PhysRevLett.41.1585}{Phys. Rev. Lett. \textbf{41}, 1585 (1978)}.
\bibitem{ref15} G. P. Korchemsky, ``Energy correlations in the end-point region,'' JHEP \textbf{01} (2020) 008, \href{https://arxiv.org/abs/1905.01444}{arXiv:1905.01444}.
\bibitem{ref17} M. A. Ebert, B. Mistlberger, and G. Vita, ``The Energy-Energy Correlation in the back-to-back limit at N\textsuperscript{3}LO and N\textsuperscript{3}LL\ensuremath{\prime},'' JHEP \textbf{08} (2021) 022, \href{https://arxiv.org/abs/2012.07859v2}{arXiv:2012.07859v2}.
\bibitem{refGeorgoudis} A. Georgoudis, ``Large-Spin Structure Constants of N=4 SYM at Any Coupling,'' \href{https://arxiv.org/abs/2611.38154}{arXiv:2611.38154}.
\bibitem{refImpactNLP} H. Chen, \textquotedblleft An Impact-Parameter Representation of Power Corrections to EEC,\textquotedblright\ \href{https://arxiv.org/abs/2612.00154v1}{arXiv:2612.00154v1}.
\bibitem{noteEECdisc} The factor \(1/256\) converts the four-loop coefficient from \(a\) to \(\widehat a=4a\). Our double discontinuity maps \(u^jv^k\) to \(-\sin(\pi j)\sin(\pi k)A^jB^k\).
\bibitem{refDMZ} L. J. Dixon, I. Moult, and H. X. Zhu, ``Collinear limit of the energy-energy correlator,'' Phys. Rev. D \textbf{100}, 014009 (2019), \href{https://arxiv.org/abs/1905.01310}{arXiv:1905.01310}.
\bibitem{refCHDispersive} S. Caron-Huot, F. Coronado, A.-K. Trinh, and Z. Zahraee, ``Bootstrapping N=4 sYM correlators using integrability,'' JHEP \textbf{02} (2023) 083, \href{https://arxiv.org/abs/2207.01615}{arXiv:2207.01615}.
\bibitem{refCHLocalization} S. Caron-Huot, F. Coronado, and Z. Zahraee, ``Bootstrapping N=4 sYM correlators using integrability and localization,'' JHEP \textbf{05} (2025) 220, \href{https://arxiv.org/abs/2412.00249}{arXiv:2412.00249}.
\bibitem{refEkhammar} S. Ekhammar, A. Georgoudis, and N. Gromov, ``Structure constants of planar N=4 SYM at any coupling,'' \href{https://arxiv.org/abs/2611.21843v1}{arXiv:2611.21843v1}.
\bibitem{ref33} S. He, C. Shi, Y. Tang, and C. Wen, ``Bootstrapping giant graviton correlators,'' Phys. Rev. D \textbf{114}, 046029 (2026), \href{https://arxiv.org/abs/2605.14281}{arXiv:2605.14281}.
\bibitem{refFGGP} S. Ferrara, A. F. Grillo, G. Parisi, and R. Gatto, ``The shadow operator formalism for conformal algebra. Vacuum expectation values and operator products,'' \href{https://doi.org/10.1007/BF02907130}{Lett. Nuovo Cim. \textbf{4}, 115 (1972)}.
\bibitem{refDO03} F. A. Dolan and H. Osborn, ``Conformal partial waves and the operator product expansion,'' Nucl. Phys. B \textbf{678}, 491 (2004), \href{https://arxiv.org/abs/hep-th/0309180}{arXiv:hep-th/0309180}.
\bibitem{refSD12} D. Simmons-Duffin, ``Projectors, shadows, and conformal blocks,'' JHEP \textbf{04} (2014) 146, \href{https://arxiv.org/abs/1204.3894}{arXiv:1204.3894}.
\bibitem{refCH17} S. Caron-Huot, ``Analyticity in spin in conformal theories,'' JHEP \textbf{09} (2017) 078, \href{https://arxiv.org/abs/1703.00278}{arXiv:1703.00278}.
\bibitem{Baune:2025ndr}
K.~Baune, J.~Broedel and Y.~Moeckli,
``A construction of single-valued elliptic polylogarithms,'' \href{https://doi.org/10.21468/scipostphys.21.1.006}{SciPost Phys. \textbf{21}, no.1, 006 (2026)}.
\bibitem{Schlotterer:2025qjv}
O.~Schlotterer, Y.~Sohnle and Y.~X.~Tao,
``Elliptic modular graph forms, equivariant iterated integrals and single-valued elliptic polylogarithms,'' \href{https://arxiv.org/abs/2511.15883}{arXiv:2511.15883}.
\end{thebibliography}
\end{document}